%% file: main.tex
\documentclass[letterpaper,twocolumn,10pt]{article}
\PassOptionsToPackage{table}{xcolor}
\usepackage{usenix2019_v3}
\usepackage{graphicx}
\usepackage{amsmath}
\usepackage{amssymb}
\usepackage{amsthm}
\usepackage{thm-restate}
\usepackage{listings}
\usepackage{booktabs}
\usepackage{tabularx}
\usepackage{xcolor}
\usepackage{enumitem}
\usepackage{tikz}
\usetikzlibrary{arrows.meta,positioning,fit,calc}
\usepackage{xspace}

\newcommand{\numbuggykernels}{111}
\newcommand{\nummergedprs}{28}

\makeatletter
\renewcommand\section{\@startsection{section}{1}{\z@}{-3.5ex plus-1ex minus-.2ex}%
  {2.3ex plus.2ex}{\reset@font\large\bf\raggedright}}
\renewcommand\subsection{\@startsection{subsection}{2}{\z@}{-3.25ex plus-1ex minus-.2ex}%
  {1.5ex plus.2ex}{\normalfont\large\bfseries\raggedright}}
\makeatother
\newcommand{\sysname}{Revolta}
\newcommand{\sys}{\sysname\xspace}
\newcommand{\para}[1]{\par\vspace{3pt}\noindent\textbf{#1}\hspace{0.5em}}

\theoremstyle{definition}
\newtheorem{definition}{Definition}
\theoremstyle{plain}
\newtheorem{theorem}{Theorem}
\newtheorem{lemma}{Lemma}

\newtheorem{proposition}{Proposition}
\theoremstyle{remark}

\makeatletter
\newcommand{\revolta@backlabel}{}
\newcommand{\restate}[2]{\def\revolta@backlabel{#2}\csname #1\endcsname*\def\revolta@backlabel{}}
\newcommand{\revolta@linknumber}[1]{%
  \ifx\revolta@backlabel\@empty\else
    \expandafter\let\csname revolta@plain@#1\expandafter\endcsname\csname the#1\endcsname
    \expandafter\edef\csname the#1\endcsname{\noexpand\protect\noexpand\hyperref[\revolta@backlabel]{\expandafter\noexpand\csname revolta@plain@#1\endcsname}}
  \fi}
\newcommand{\revolta@wrapthm}[1]{
  \expandafter\let\csname revolta@orig@#1\expandafter\endcsname\csname #1\endcsname
  \expandafter\def\csname #1\endcsname{\revolta@linknumber{#1}\csname revolta@orig@#1\endcsname}}
\revolta@wrapthm{theorem}\revolta@wrapthm{lemma}\revolta@wrapthm{corollary}
\makeatother

\newcounter{algorithm}
\newsavebox{\algboxsave}
\newenvironment{algbox}[2]{%
  \par\smallskip\noindent
  \begin{minipage}{\columnwidth}
  \refstepcounter{algorithm}\label{#2}%
  {\small\raggedright Algorithm~\thealgorithm: #1\par}\vspace{2pt}%
  \begin{lrbox}{\algboxsave}\begin{minipage}{\dimexpr\columnwidth-2\fboxsep-2\fboxrule\relax}
  \normalfont\footnotesize\raggedright
}{%
  \end{minipage}\end{lrbox}\noindent\fbox{\usebox{\algboxsave}}%
  \end{minipage}\smallskip\par
}

\newcommand{\dep}{\rightsquigarrow}
\newcommand{\lift}[1]{\uparrow_{#1}}
\newcommand{\Loc}{\mathit{Loc}}
\newcommand{\Val}{\mathit{Val}}
\newcommand{\ret}{\mathit{ret}}
\newcommand{\globalGenMap}{\mathcal{G}}
\newcommand{\Out}{\mathit{Out}}

\newcommand{\execsub}{\mathrm{exec}}

\newcommand{\ltExec}{<_{\execsub}}

\newcommand{\R}{\mathbb{R}}

\newcommand{\Z}{\mathbb{Z}}
\newcommand{\N}{\mathbb{N}}
\setlist[itemize]{leftmargin=1.1em,itemsep=1pt,topsep=2pt,parsep=0pt}
\lstdefinestyle{casestudy}{language=Python,
  basicstyle=\ttfamily\footnotesize}

\title{\Large\bf \sysname: A Multi-ISA Framework for Verifying Machine Learning Kernels}
\author{%
  {\rm Fran\c{c}ois Costa\textsuperscript{1,*}, Mark Chen\textsuperscript{1,*},
    Merritt Vassallo\textsuperscript{1}, Christos Kozyrakis\textsuperscript{1}}\\
  {\rm Thomas Bourgeat\textsuperscript{2}, Alex Aiken\textsuperscript{1},
    Charly Castes\textsuperscript{2}, Azalia Mirhoseini\textsuperscript{1}}\\[0.4em]
  \textsuperscript{1}Stanford University\qquad\textsuperscript{2}EPFL\\[0.2em]
  {\normalfont\small\textsuperscript{*}Equal contribution.}}
\date{}

\hypersetup{
  pdftitle={Revolta: An LLVM-Style Framework for Verifying Machine Learning Kernels},
  pdfauthor={Fran\c{c}ois Costa, Mark Chen, Merritt Vassallo, Christos Kozyrakis, Thomas Bourgeat, Alex Aiken, Charly Castes, Azalia Mirhoseini}
}

\begin{document}
\maketitle

\suppressfloats[t]
\input{figures/overview}

\input{sections/abstract}
\input{sections/introduction}
\input{sections/background-motivation}
\input{sections/design-overview}
\input{sections/checks-and-lifting}
\input{sections/implementation}
\input{sections/evaluation}
\input{sections/related-work}
\input{sections/conclusion}
\input{sections/acknowledgments}
\label{body:end}

\clearpage
\bibliographystyle{plain}
\bibliography{references}

\clearpage
\appendix
\input{sections/appendix-proofs}
\input{sections/appendix-ptx}
\input{sections/appendix-amd}
\input{sections/appendix-trainium}

\end{document}

%% file: figures/overview.tex
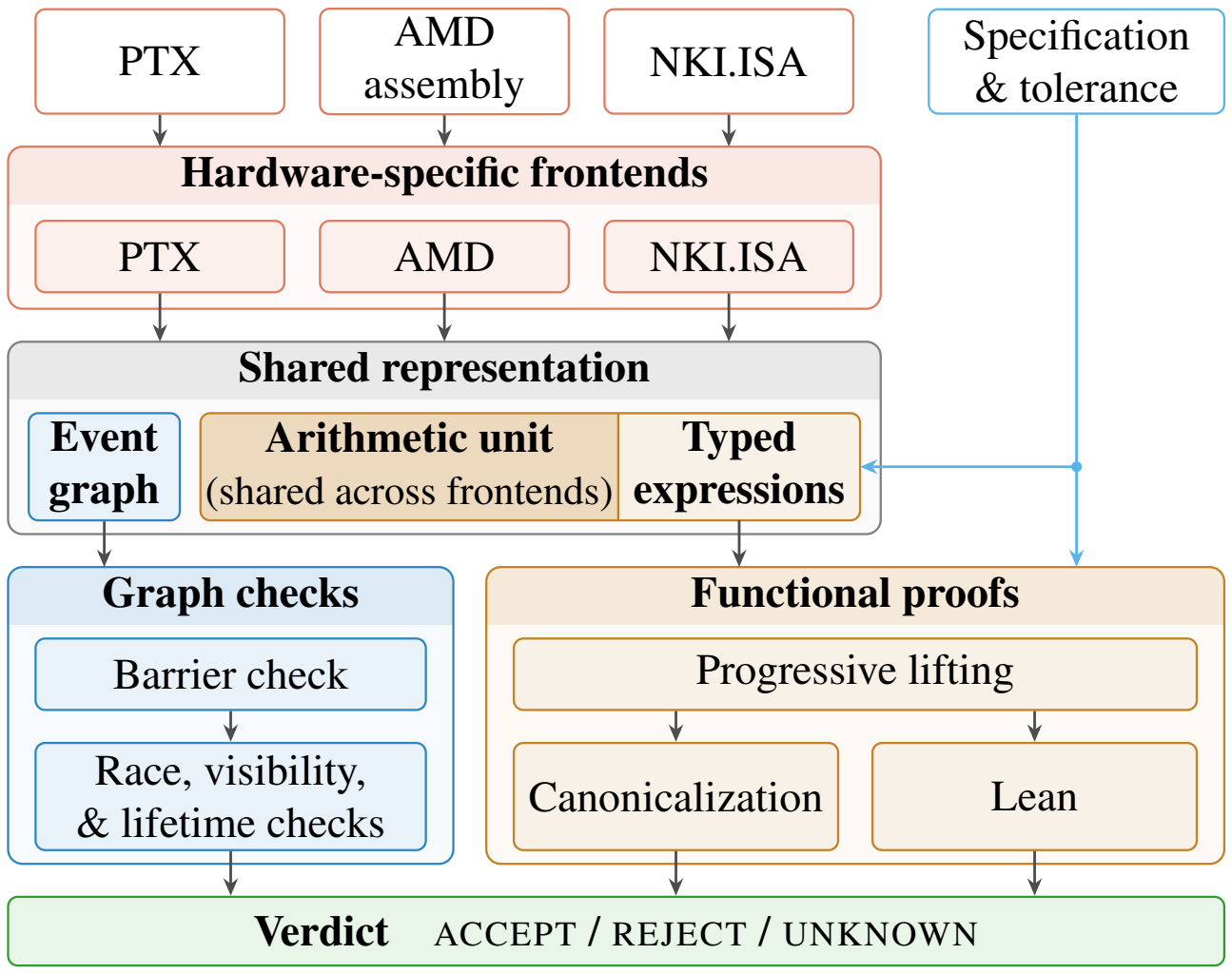
\begin{figure}[t]
\centering
\definecolor{archFrontend}{HTML}{E07A5F}
\definecolor{archGraph}{HTML}{2E86C1}
\definecolor{archExpr}{HTML}{C28225}
\definecolor{archContract}{HTML}{56B4E9}
\definecolor{archVerdict}{HTML}{2CA02C}
\colorlet{archShared}{black!50}
\def\stage#1#2#3#4#5#6{%
  \begin{scope}
    \clip[rounded corners=3pt] (#2, #3) rectangle (#4, #5);
    \fill[#1!4] (#2, #3) rectangle (#4, #5);
    \fill[#1!17] (#2, #3) rectangle (#4, #3+0.42);
  \end{scope}
  \draw[rounded corners=3pt, line width=0.45pt, draw=#1]
    (#2, #3) rectangle (#4, #5);
  \node[title] at ({(#2+#4)/2}, #3+0.21) {#6};}
\resizebox{\columnwidth}{!}{%
\begin{tikzpicture}[
  x=1cm, y=-1cm,
  font=\small,
  title/.style={font=\small\bfseries, inner sep=0pt},
  box/.style={draw, line width=0.45pt, rounded corners=2pt,
    align=center, inner xsep=2pt, inner ysep=1.5pt,
    font=\fontsize{9}{10.8}\selectfont, minimum height=0.52cm},
  input/.style={box, fill=white, minimum width=1.81cm,
    minimum height=0.76cm},
  frontcolor/.style={draw=archFrontend, fill=archFrontend!11},
  graphcolor/.style={draw=archGraph, fill=archGraph!11},
  exprcolor/.style={draw=archExpr, fill=archExpr!11},
  cell/.style={align=center, inner sep=0pt, outer sep=0pt,
    font=\fontsize{9}{10.8}\selectfont, minimum height=0.78cm},
  arr/.style={-{Stealth[length=3.6pt,width=3pt]},
    draw=black!70, line width=0.55pt},
  contract/.style={arr, draw=archContract}
]
  \stage{archFrontend}{0}{1.00}{6.35}{2.18}{Hardware-specific frontends}
  \stage{archShared}{0}{2.42}{6.35}{3.82}{Shared representation}
  \stage{archGraph}{0}{4.06}{3.24}{6.22}{Graph checks}
  \stage{archExpr}{3.48}{4.06}{8.85}{6.22}{Functional proofs}

  \node[input, draw=archFrontend] (ptxin) at (1.105, 0.38) {PTX};
  \node[input, draw=archFrontend] (amdin) at (3.175, 0.38)
    {AMD\\assembly};
  \node[input, draw=archFrontend] (nkiin) at (5.245, 0.38) {NKI.ISA};
  \node[input, draw=archContract, minimum width=2.15cm] (spec)
    at (7.775, 0.38) {Specification\\\& tolerance};

  \node[box, frontcolor, minimum width=1.81cm] (ptx) at (1.105, 1.80) {PTX};
  \node[box, frontcolor, minimum width=1.81cm] (amd) at (3.175, 1.80) {AMD};
  \node[box, frontcolor, minimum width=1.81cm] (nki) at (5.245, 1.80)
    {NKI.ISA};
  \node[box, graphcolor, minimum width=1.10cm, minimum height=0.78cm]
    (graph) at (0.70, 3.33) {\textbf{Event}\\\textbf{graph}};
  \begin{scope}
    \clip[rounded corners=2pt] (1.40, 2.94) rectangle (6.20, 3.72);
    \fill[archExpr!11] (1.40, 2.94) rectangle (6.20, 3.72);
    \fill[archExpr!30] (1.40, 2.94) rectangle (4.44, 3.72);
  \end{scope}
  \draw[archExpr, line width=0.45pt] (4.44, 2.94) -- (4.44, 3.72);
  \draw[archExpr, line width=0.45pt, rounded corners=2pt]
    (1.40, 2.94) rectangle (6.20, 3.72);
  \node[cell, minimum width=3.04cm] (arith) at (2.92, 3.33)
    {\textbf{Arithmetic unit}\\
     {\fontsize{8.4}{9.6}\selectfont (shared across frontends)}};
  \node[cell, minimum width=1.76cm] (expr) at (5.32, 3.33)
    {\textbf{Typed}\\\textbf{expressions}};

  \node[box, graphcolor, minimum width=2.84cm] (bchk) at (1.62, 4.84)
    {Barrier check};
  \node[box, graphcolor, minimum width=2.84cm, minimum height=0.78cm]
    (gchk) at (1.62, 5.73) {Race, visibility,\\\& lifetime checks};
  \node[box, exprcolor, minimum width=4.97cm] (lift) at (6.165, 4.84)
    {Progressive lifting};
  \node[box, exprcolor, minimum width=2.36cm, minimum height=0.78cm]
    (eqsat) at (4.86, 5.73) {Canonicalization};
  \node[box, exprcolor, minimum width=2.36cm, minimum height=0.78cm]
    (lean) at (7.47, 5.73) {Lean};

  \node[box, draw=archVerdict, fill=archVerdict!11,
    minimum width=8.85cm, minimum height=0.50cm, inner xsep=0pt]
    (verd) at (4.425, 6.71)
    {\textbf{Verdict}\quad
     \textsc{accept} / \textsc{reject} / \textsc{unknown}};

  \foreach \s in {ptxin, amdin, nkiin}
    \draw[arr] (\s.south) -- (\s.south |- 0, 1.00);
  \foreach \s in {ptx, amd, nki}
    \draw[arr] (\s.south) -- (\s.south |- 0, 2.42);
  \foreach \s in {graph, expr}
    \draw[arr] (\s.south) -- (\s.south |- 0, 4.06);
  \draw[arr] (bchk) -- (gchk);
  \foreach \s in {eqsat, lean}
    \draw[arr] (\s.north |- lift.south) -- (\s.north);
  \foreach \s in {gchk, eqsat, lean}
    \draw[arr] (\s.south) -- (\s.south |- verd.north);

  \draw[contract] (spec.south) -- (spec.south |- 0, 4.06);
  \draw[contract] (spec.south |- expr.east) -- (expr.east);
  \fill[archContract] (spec.south |- expr.east) circle[radius=1.1pt];
\end{tikzpicture}%
}
\caption{A shared verification pipeline for multiple ISAs.
Hardware-specific frontends share a common arithmetic unit and feed
shared graph checks and lifting, separating concurrency and
numerical reasoning from instruction decoding.}
\label{fig:arch}
\end{figure}

%% file: sections/abstract.tex
\begin{abstract}

AI agents have become very effective at generating and optimizing machine learning kernels, enabling the development of highly-specialized kernels at scale across a wide variety of accelerators.
Automated kernel verification is the bottleneck of that process, both for quick validation within the agent loop and to enable the safe deployment of optimized kernels.
Yet, existing verification tools provide limited support for asynchronous execution, target a single accelerator, and do not support common optimization patterns such as direct bit manipulations and mathematical approximations.

We present \sys{}, an accelerator-agnostic kernel verification framework with support for features and optimizations found in production-grade kernels.
With \sys{}, accelerator-specific frontends emit a shared representation consisting of an event graph and typed expressions.
We show how the event graph enables synchronization and race detection checks across accelerator families.
For well-synchronized kernels, we recover high-level mathematical intent despite approximations and bit-level manipulation.
A fast canonicalization backend checks exact equivalence, while Lean handles harder proofs and error bounds.

We implement support for NVIDIA PTX, AMD assembly, and AWS Trainium's NKI.ISA, and evaluate \sys{} across 841 kernels.
\sys{} successfully verifies all 72 tested matrix multiplications with fused activations, as well as kernels with bit-level manipulations.
We uncover bugs in \numbuggykernels{} kernels, with \nummergedprs{} fixes accepted by maintainers so far\footnote{22 merged, 6 accepted by maintainers, incl. one independent rediscovery.}, including in vLLM, CUTLASS, TensorRT-LLM, HipKittens, FlyDSL, AITER, and the NKI Library, spanning all three ISAs.

\end{abstract}

%% file: sections/introduction.tex
\section{Introduction}
\label{sec:introduction}

We envision using large language models (LLMs) to pursue extreme
software specialization: generating optimized ML kernels for every
combination of model, workload, and hardware. Until now, optimizing
kernels has been slow, intricate work done mostly by experts: porting
FlashAttention to NVIDIA's Blackwell GPUs, for example, took about a
year~\cite{zadouri2026flashattention4}. As LLMs rapidly improve at
writing kernel
code~\cite{ouyang2025kernelbench,baronio2026kevin,costa2026aicompiler,kdaRepository},
kernel generation is shifting: they now complement or outperform compilers and
autotuners~\cite{chen2018tvm,zheng2020ansor,wu2025mirage},
domain-specific languages~\cite{tillet2019triton,wang2025tilelang,nvidiaCuteDsl,jaxPallas},
and expert-written
libraries~\cite{chetlur2014cudnn,cutlassRepository,thunderKittensRepository}.
Rapid hardware evolution compounds the challenge. Successive
generations within a vendor's product line introduce new
instructions, memory layouts, and asynchronous execution
mechanisms~\cite{nvidiaHopperTuning,nvidiaBlackwellGemm} to which kernel
libraries must adapt~\cite{shah2024flashattention3,zadouri2026flashattention4}.
Meanwhile, established
vendors~\cite{amdCdna4Isa,googleTpuArchitecture,awsNkiInterface}, new
entrants~\cite{cerebrasArchitecture,tenstorrentArchitecture},
custom-accelerator
projects~\cite{openai2026jalapeno,fractileHardware,etchedInferenceClusters,pope2026matxone},
and AI-assisted chip design~\cite{ricursiveIntelligence} bring
distinct instruction set architectures (ISAs), memory organizations,
and synchronization semantics. The resulting volume and diversity of
generated code make manual validation impractical.
Differential testing enables quick validation, but only covers a fraction of the input space and is susceptible to reward hacking~\cite{ouyang2025kernelbench,zhang2026kernelbenchverified}.
Deploying generated kernels at scale requires efficient formal validation across accelerators.

A number of systems go beyond testing, and formally check a complete GPU
kernel against a reference for every admissible
input~\cite{driscoll2026volta,costa2026aicompiler,gargary2026resolve,vu2026racer}.
These verifiers lift kernel instructions into mathematical expressions over
real ($\mathbb{R}$) values, and check for equality with the reference.
Today, these verifiers do not support all features and optimizations used in production kernels.
We use two kernels for illustration:
BitDelta, a quantized matrix multiplication (GEMM)~\cite{liu2024bitdelta}, which unpacks one-bit weight differences using shifts and boolean operations; and
second, a warp-specialized GEMM fused with \(\tanh\)-approximated GELU~\cite{pytorchGelu}, where producers copy tiles asynchronously while consumers multiply them.

\input{figures/lifting-problem}
Existing verifiers lift instructions directly into untyped real-valued expressions, but fail to recognize bit-level idioms and numerical approximations.
They discard bit-level encodings and rely on hardcoded patterns, such as recognizing a 16-bit right shift of two packed FP16 values as a \texttt{mov} of the upper float (Figure~\ref{fig:lifting-problem}(a)).
Whenever no pattern matches, as in BitDelta's bit-unpacking shift
(Figure~\ref{fig:lifting-problem}(b)), lifting fails, excluding the
broad class of low-precision, quantized, and binarized
kernels~\cite{marlinKernel,hubara2016bnn}.
Verifiers also compare canonical forms for strict equality, and thus
reject mathematical approximations, even when they stay within tolerance for all valid inputs.
The commonly used \(\tanh\)-based GELU approximation of the fused GEMM would be rejected.

Further, current verifiers do not model newer synchronization primitives, such as barriers counting both arriving threads and copied
bytes~\cite{sharma2015weft,driscoll2026volta}.
Accelerators overlap data transfers with computation through asynchronous operations~\cite{nvidiaHopperTuning,amdCdna4Isa,awsNkiInterface}.
In the fused GEMM, a synchronization error can lead to a consumer reading a tile before its copy completes, non-deterministically, invalidating the lifted expression.

Finally, verifiers target a single ISA, even though kernels must run across a large variety of accelerators.
Supporting \(N\) ISAs with \(M\) analyses requires \(N \times M\)
implementations, which cannot keep pace with the rapid proliferation
of accelerators.

Building on these observations, we introduce \textbf{\sys}, a multi-ISA
verification platform for ML kernels.
\sys verifies assembly, the common denominator to which
languages~\cite{baronio2026kevin}, DSLs~\cite{wang2025geak,saba2026cutegen},
compiler IRs~\cite{chen2018tvm,ye2026cake}, and assembly-emitting
agents~\cite{costa2026aicompiler} all lower, covering both generated
code and compiler transformations. Our key insight is that lifting
and race checking are orthogonal to the ISA-specific task of defining
instruction and synchronization semantics. As in
LLVM~\cite{lattner2004llvm}, hardware-specific frontends
emit a \emph{shared representation} on which analysis passes execute: each
frontend symbolically executes the kernel into \emph{typed
expressions} for the values it computes and an \emph{event graph} of
program order, asynchronous operations, and synchronization
dependencies.
We target kernels whose memory addresses and synchronization
are determined by the launch configuration and scalar arguments, with
barrier arrivals matched to waits independently of the
schedule.\footnote{This rules out data-dependent
indexing, atomics, and flag-based or timing-dependent synchronization
(\S\ref{sec:limits}).} This class is pervasive across all three platforms, covering GEMM,
attention, normalization, activation, and convolution kernels across
22 production libraries (\S\ref{sec:eval-libraries}).
Figure~\ref{fig:arch} shows how \sys{} separates hardware-specific frontends from shared proofs and graph checks to address these limitations.

\emph{Lifting.} To lift kernels using bit-level operations and approximations, \sys combines
typed expressions with type-aware \emph{progressive lifting}.
\sys{} uses operand types and widths to recover the arithmetic operator from bit manipulations, such as BitDelta's shift.
Substitution lifting recognizes approximations of higher-level
computations rather than requiring strict equality, such as the fused
GEMM's GELU. Fast
canonicalization then checks the lifted expression cheaply, falling
back to Lean for harder proofs and error bounds
(\S\ref{sec:backends-overview}).

\emph{Synchronization.} To rule out races, \sys runs three shared checks on the shared event graph.
The barrier check handles warp-specialized kernels like the fused GEMM, ensuring every schedule pairs the same arrivals and waits.
The race check rejects conflicting accesses with no path between them, such as a tile's copy and its read.
Reusable custom checks enforce ISA-specific barrier, visibility, and lifetime rules declared by each frontend on the shared event graph.

\emph{Portability.} Each frontend produces only typed expressions and
the shared event graph with its declared rules; the
\emph{arithmetic unit}, lifting, graph checks, and solvers are shared.

We evaluated \sys on 841 kernels
(\S\ref{sec:eval-libraries}). Within its supported kernel class and
numerical semantics (\S\ref{sec:limits}), it finds bugs affecting
67 of 590 PTX kernels, 38 of 137 AMD assembly kernels, four of 42
kernels in Trainium's NKI.ISA model, and two of 72 fused GEMMs.
Synchronization and race defects are more common on PTX, whereas
arithmetic and indexing defects dominate on AMD.
Trainium's high-level NKI.ISA
interface hides native instructions and compiler-generated
synchronization, exposing only a subset of bugs.
We reported all findings, and maintainers have accepted \nummergedprs{}
pull requests across the three ecosystems.

This paper makes three core contributions:
\begin{itemize}
  \item \textbf{Modular multi-ISA verification via a shared IR.}
    Lowering assembly into an event
    graph with custom checks and typed expressions, \sys
    decouples ISA instruction semantics from verification
    (\S\ref{sec:system-architecture}, \S\ref{sec:frontends}). With
    PTX, AMD assembly, and Trainium NKI.ISA frontends, we verify
    841 kernels and find bugs in \numbuggykernels{}, with
    \nummergedprs{} upstream fixes accepted (\S\ref{sec:evaluation}).

  \item \textbf{Single-trace schedule reduction for asynchronous kernels.}
    On the shared event graph, \sys certifies that every valid hardware
    schedule matches one simulated trace and rules out races by enforcing
    properties on that graph.

  \item \textbf{Progressive lifting over typed expressions.}
    Over typed expressions, \sys lifts low-level instructions into
    mathematical operators in stages, recovering numerical operations
    from bit-level code and recognizing approximations so backends can
    verify equivalence within tolerance (\S\ref{sec:lifting-overview}).
\end{itemize}

%% file: figures/lifting-problem.tex
\begin{figure}[t]
\centering
\definecolor{archExpr}{HTML}{C28225}
\definecolor{archVerdict}{HTML}{2CA02C}
\definecolor{liftReject}{HTML}{D55E00}
\definecolor{failText}{HTML}{B3261E}
\resizebox{\columnwidth}{!}{%
\begin{tikzpicture}[
  x=1cm, y=-1cm, font=\small,
  card/.style={rounded corners=3pt, draw=archExpr, fill=archExpr!4},
  rule/.style={draw=archExpr!35},
  hd/.style={font=\small\bfseries, inner sep=0pt},
  cell/.style={draw=black!55, fill=white, anchor=west, outer sep=0pt,
    inner sep=0pt, minimum height=0.40cm,
    text height=1.55ex, text depth=0.45ex},
  zero/.style={cell, fill=black!8, text=black!60},
  hit/.style={cell, draw=archExpr!85!black, fill=archExpr!30},
  rw/.style={-{Stealth[length=4.5pt,width=4pt]}, line width=0.8pt,
    draw=archExpr!75!black},
  ty/.style={text=black!70, inner sep=0pt}
]
  \path[use as bounding box] (0,0) rectangle (8.85,2.48);

  \draw[card] (0.02,0.02) rectangle (4.33,2.46);
  \draw[rule] (0.02,0.46) -- (4.33,0.46);
  \node[hd] at (2.175,0.24) {(a) Shift by 16: a \texttt{mov}};
  \node[ty, anchor=east] at (0.62,0.85) {$p$};
  \node[hit,  minimum width=1.45cm] at (0.725,0.85) {$a \cdot b$};
  \node[cell, minimum width=1.45cm] at (2.175,0.85) {$c + d$};
  \draw[rw] (2.175,1.11) -- (2.175,1.45);
  \node[ty, anchor=west] at (2.33,1.28) {$\mathsf{shr}(p,16)$};
  \node[zero, minimum width=1.45cm] at (0.725,1.71) {$0$};
  \node[hit,  minimum width=1.45cm] at (2.175,1.71) {$a \cdot b$};
  \node[ty, text=archVerdict] at (2.175,2.20)
    {$\checkmark$ recognized as $a \cdot b$};

  \draw[card] (4.52,0.02) rectangle (8.83,2.46);
  \draw[rule] (4.52,0.46) -- (8.83,0.46);
  \node[hd] at (6.675,0.24) {(b) BitDelta: unpack bit $s$};
  \node[ty, anchor=east] at (4.95,0.85) {$x$};
  \node[cell, minimum width=0.60cm] at (5.025,0.85) {$b_{31}$};
  \node[cell, minimum width=0.75cm] at (5.625,0.85) {$\cdots$};
  \node[hit,  minimum width=0.60cm] at (6.375,0.85) {$b_s$};
  \node[cell, minimum width=0.75cm] at (6.975,0.85) {$\cdots$};
  \node[cell, minimum width=0.60cm] at (7.725,0.85) {$b_0$};
  \draw[rw] (5.55,1.11) -- (5.55,1.45);
  \node[ty, anchor=west] at (5.70,1.28)
    {$\mathsf{and}(\mathsf{ashr}(x,s),1)$};
  \node[zero, minimum width=2.70cm] at (5.025,1.71) {$0\;\cdots\;0$};
  \node[hit,  minimum width=0.60cm] at (7.725,1.71) {$b_s$};
  \node[ty, text=failText] at (6.675,2.20)
    {$\times$ no pattern: unsupported};
\end{tikzpicture}%
}
\caption{Two shifts on symbolic words. Current verifiers recognize (a)
as a special pattern but treat (b) as unsupported.}
\label{fig:lifting-problem}
\end{figure}
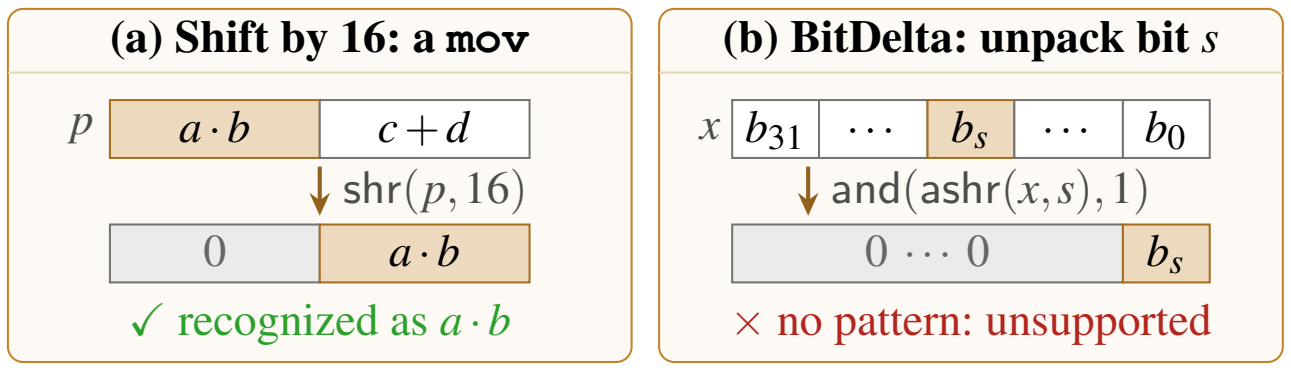

%% file: sections/background-motivation.tex
\section{Background and Motivation}
\label{sec:background-motivation}

\label{sec:kernels}
\label{sec:contract}
Agents generate specialized machine learning kernels using
languages~\cite{baronio2026kevin}, DSLs~\cite{wang2025geak,saba2026cutegen},
compiler frameworks~\cite{chen2018tvm}, and intermediate
representations~\cite{ye2026cake}, or writing assembly
directly~\cite{costa2026aicompiler}.
Verifying kernels at the assembly level therefore covers both agent decisions and compiler transformations, independently of the original framework or abstraction.

Verification can be a solution to the rapid increase in hardware specialization and accelerator diversity, but supporting such a variety of ISAs can be challenging.
Among established vendors~\cite{nvidiaPtxIsa,amdCdna4Isa,googleTpuArchitecture,awsNkiInterface}, new entrants~\cite{cerebrasArchitecture,tenstorrentArchitecture}, emerging custom accelerators~\cite{openai2026jalapeno,fractileHardware,etchedInferenceClusters,pope2026matxone}, and AI-assisted chip designs~\cite{ricursiveIntelligence}, verification must accommodate differences in instructions,
synchronization, and numerical formats across hardware families and
generations~\cite{nvidiaAmpereTuning,nvidiaHopperTuning,nvidiaBlackwellGemm}.

Verifiers such as Volta~\cite{driscoll2026volta} \emph{lift} assembly
into a high-level arithmetic expression for comparison with a reference
(\S\ref{sec:introduction}). This leads to two challenges.
First, the expression must be unique: races involving asynchronous
transfers and computation~\cite{nvidiaHopperTuning,amdCdna4Isa,awsNkiInterface}
can make it schedule-dependent. Overwriting a buffer while an
asynchronous operation reads it can expose either old or new values.
Current verifiers lack a generic mechanism to detect these races across
ISAs (\S\ref{sec:challenge-concurrency}). Second, lifting must recognize
bit-level manipulations and bound approximations (\S\ref{sec:gaps}).
A bit pattern's meaning depends on its type: flipping the sign bit
negates a floating-point value but not a two's-complement integer.
Similarly, the validity of an analytical approximation, such as a $\tanh$-based GELU~\cite{pytorchGelu} implementation, depends on the error tolerance on the input domain.
Recovering types and high-level structure from machine code remains
difficult, as studies of decompilation and type reconstruction
show~\cite{dramko2024taxonomy,liu2020decompilation,noonan2016polymorphic,sirlanci2025decompilers}.
This lifting must therefore be decoupled from ISA-specific expression
extraction, so improvements can be shared across targets.
Figure~\ref{fig:arch} illustrates this separation: ISA-specific
frontends feed shared synchronization checks and expression lifting.
Section~\ref{sec:overview} describes the resulting multi-ISA verifier.

\subsection{Challenge 1: Verifying Concurrency and Memory Visibility Across Accelerators}
\label{sec:challenge-concurrency}\label{sec:ordering-overview}

Modern high-performance accelerators rely on concurrent and asynchronous
execution to overlap data movement with computation.
Independent transfer and compute engines allow the kernel to concurrently process a tile and fetch the next one.
Pipelining these stages hides memory latency and keeps compute units
busy, improving
throughput~\cite{nvidiaCudaAsyncCopies,awsTrainiumArchitecture}.
Yet the very overlap that delivers these speedups makes kernels far
harder to reason about, because issuing an operation no longer implies
that its memory accesses have completed or become visible.
For each architecture, verification must track the mechanisms that
order accesses and establish visibility.

On NVIDIA Blackwell SM100 GPUs, synchronization combines thread
coordination with the ordering and visibility rules of asynchronous
engines~\cite{nvidiaPtxIsa,nvidiaBlackwellGemm}. Barriers require
consistent participants, scopes, arrival counts, and phases, while
accesses that cross memory proxies need fences such as
\texttt{fence.proxy.async}. Asynchronous copies issued through
\texttt{cp.async} or the Tensor Memory Accelerator (TMA) can remain in
flight while computation proceeds, so their completion must be
observed before consuming results or reusing buffers. Tensor Core
(\texttt{tcgen05}) operations add their own completion waits, fences,
and tensor-memory lifetime rules.
AMD CDNA4 tracks \texttt{vmcnt}/\texttt{lgkmcnt} completion
through \texttt{s\_waitcnt}, LDS synchronization through \texttt{s\_barrier},
active-lane masks, and instruction-specific register
hazards~\cite{amdCdna4Isa}.
On AWS Trainium, engines run asynchronous, pipelined instruction
streams. The guaranteed order is mainly the one that semaphores make
explicit: an instruction waits at issue for a counter that others
increment at
retirement~\cite{awsTrainiumArchitecture,sung2027barrierfree}.
Concurrent accesses to one address with at least one write race if this partial order leaves them unordered (Appendix~\ref{app:trainium-assumptions}).

More generally, consider an asynchronous operation that reads a buffer element $b$ to compute $y=2b$. The buffer initially contains $b_0 = 1$, and the producer later overwrites it with $b_1 = 3$.
Without synchronization, the read can precede or follow the overwrite, resulting in either $y=2$ or $y=6$.
Lifting these two schedules yields different algebraic expressions: $y = 2 \times b_0$, and $y = 2 \times b_1$.
Merely issuing the computation before the overwrite does not order the asynchronous read.
Synchronization that waits for the read to complete before overwriting prevents this hazard.
The resulting read $\rightarrow$ sync $\rightarrow$ overwrite order
makes every permitted schedule lift to $2b_0$.

Existing kernel verifiers
specialize their execution and synchronization models to one
architecture~\cite{driscoll2026volta,costa2026aicompiler,wu2026sentryward}.
A shared verifier must preserve these different ordering and visibility
rules while checking the same underlying requirements.

\subsection{Challenge 2: Verifying Bit-Level Manipulations and Numerical Approximations}
\label{sec:gaps}

The absence of races guarantees that a kernel lifts to a unique
arithmetic expression (\S\ref{sec:challenge-concurrency}).\footnote{Arithmetic
expressions may include conditionals to model branching, such as
\texttt{if} expressions whose conditions depend on input values.}
Yet, for optimized kernels, that expression might not obviously correspond to the desired computation.
Lifting must handle two subtleties, for which current
verifiers offer limited support: bit-level manipulations, whose
meaning depends on the type and bit pattern of their
operands, and numerical approximations, which make a kernel match its
reference only within a bounded error.

\para{Bit-level manipulations.}
Some kernels implement or approximate numerical operations through
sequences of bitwise instructions that act directly on binary
representations, avoiding expensive arithmetic and conversion
operations.
\emph{The challenge is that the same bitwise sequence implements
different numerical computations depending on the data type and bit
width of its operands.}
Lifting a bitwise sequence into a higher-level expression must
therefore respect the original bit widths and operand types so that
the lifted expression agrees on every valid input. For example,
shifting the 8-bit pattern \texttt{10000000} right by one bit yields
\texttt{01000000} under an unsigned logical shift and
\texttt{11000000} under a signed arithmetic shift, so a verifier must
lift them to distinct arithmetic functions.

\input{figures/shared-ir}

In practice, the optimized BitDelta kernel~\cite{liu2024bitdelta}
packs one-bit weight differences into integer words and decodes them
into FP16 operands through shifts, masks, and Boolean
operations~\cite{costa2026aicompiler}. Lifting such code requires two
things. First, it must isolate a generic bit-extraction primitive from
the surrounding bit manipulations, rather than hardcoding a
kernel-specific rule. Second, every rewrite must preserve exact
equivalence under the operands' types and widths, ensuring the lifted
expression yields the same FP16 values, $-1$ for $b=0$ and $+1$ for
$b=1$, as the bitwise sequence on all valid bit patterns.

\para{Numerical approximations.}\label{sec:sigmoid-challenge}
Machine learning kernels routinely approximate the mathematical
functions in their specifications, computing an expression
$\widetilde g$ that differs from the reference function $g$.
\emph{Verification must recognize which reference function $g$ an
expression $\widetilde g$ approximates and establish a sound error
bound $|\widetilde g(x) - g(x)| \leq \varepsilon$ over the valid input
domain $D$ for a user-specified tolerance $\varepsilon$.}
Checking strict algebraic equality rejects valid kernels whenever
$\widetilde g \neq g$.
A verifier must therefore track
piecewise domain guards alongside explicit error bounds, either by
discharging $|\widetilde g(x) - g(x)| \leq \varepsilon$ directly or by
replacing $\widetilde g$ with $g$ under a certified error bound.
Approximations arise for three reasons.

\textit{Absence of a closed-form solution:} The function may have no closed form in elementary functions.
GELU is defined as $g(x)=x\Phi(x)$, where $\Phi$ is the standard normal
cumulative distribution function, defined by an integral that must be
evaluated numerically~\cite{nistNormalDistribution}. PyTorch provides
an approximation that uses a cubic polynomial and
$\tanh$~\cite{pytorchGelu}:
\[
  g(x)\approx\widetilde g(x)=\tfrac{x}{2}\left[1+\tanh\left(
    \sqrt{\tfrac{2}{\pi}}(x+0.044715x^3)\right)\right].
\]

\textit{Performance:} Approximations improve performance even when an
exact elementary formula exists.
Kernels replace expensive operations with polynomial evaluations or,
for low-precision inputs, with lookup tables: an FP8 GELU kernel
stores 256 precomputed FP16 entries, one per input bit
pattern~\cite{costa2026aicompiler}.
Triton's backends introduce such polynomials by linking vendor math
libraries as LLVM bitcode, OCML on AMD~\cite{tritonAmdMathLibrary} and
\texttt{libdevice} on NVIDIA~\cite{tritonNvidiaMathLibrary}, often
combined with range reduction. OCML's FP32 \texttt{tanh} uses an odd
degree-11 polynomial for $|x|<0.625$, $\tanh(x)\approx x+x^3P_4(x^2)$,
evaluated through nested multiply-adds instead of an
exponential~\cite{amdOcmlTanh}. Verification must preserve the guard $|x|<0.625$ and bound
the polynomial's error against $\tanh$ there.

\textit{Numerical stability:} Compilers and kernels also introduce
approximations to prevent overflow or underflow in finite precision.
For example, evaluating $e^x$ directly in activations such as softmax
or sigmoid can overflow or underflow to zero on large inputs, so
implementations shift or rescale exponents before exponentiating.
For instance, LLVM's AMDGPU backend rescales intermediates during exponential lowering to avoid subnormal underflow~\cite{llvmAmdgpuExpLowering}. For sigmoid
$\sigma(a)=1/(1+e^{-a})$, sufficiently large positive inputs shift the
argument from $-a$ to $64-a$ and scale the result by
$c\approx e^{-64}$, replacing $e^{-a}$ with $c e^{64-a}$. Exact
scaling would preserve the real-valued expression, but LLVM rounds $c$
to FP32, so verification must retain the branch guard and account for
the bounded discrepancy between $c e^{64-a}$ and $e^{-a}$.

%% file: figures/shared-ir.tex
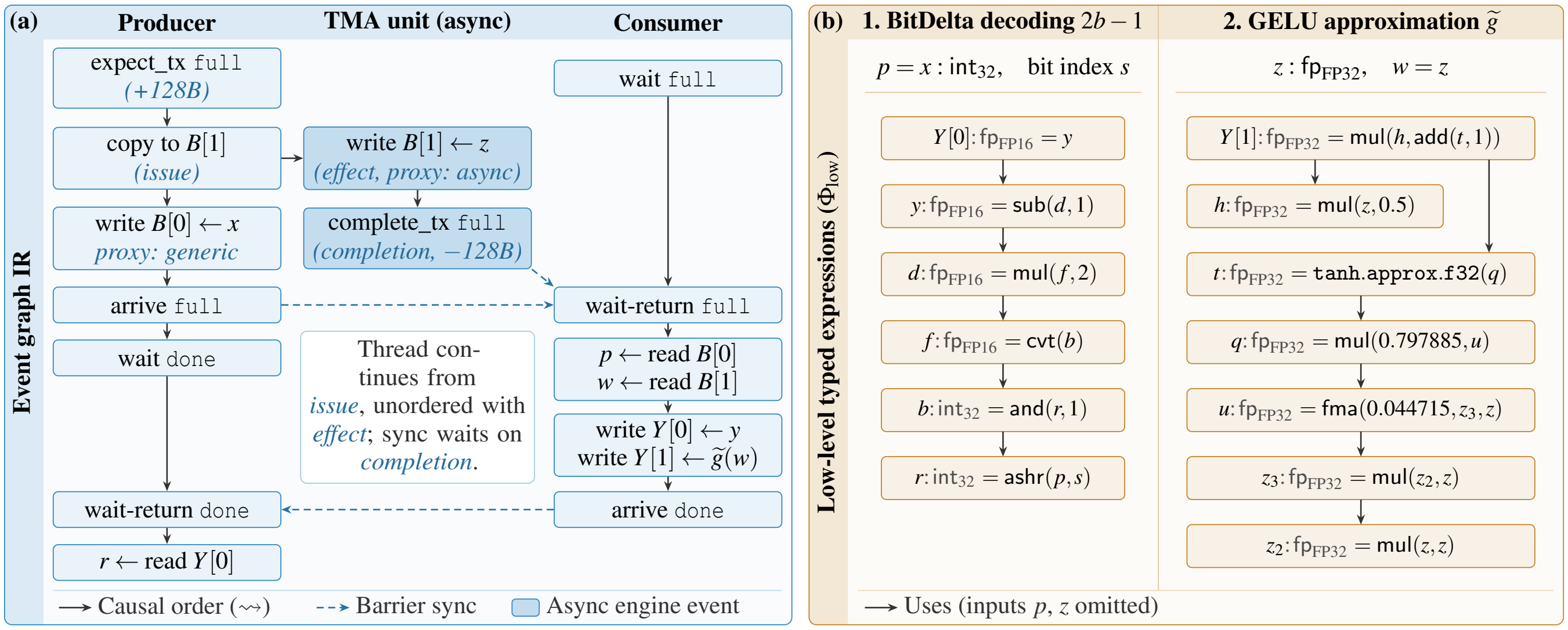
\begin{figure*}[!t]
\centering
\definecolor{archGraph}{HTML}{2E86C1}
\definecolor{archExpr}{HTML}{C28225}
\newcommand{\evprop}[1]{{\fontsize{9.8}{10.8}\selectfont\itshape\color{archGraph!80!black}#1}}%
\resizebox{\textwidth}{!}{%
\begin{tikzpicture}[
  x=1cm, y=-1cm,
  font=\fontsize{9.8}{11.4}\selectfont,
  hd/.style={font=\fontsize{9.8}{11.4}\selectfont\bfseries, inner sep=0pt},
  spine/.style={hd, rotate=90},
  arr/.style={-{Stealth[length=4.0pt,width=3.2pt]}, semithick, draw=black!80},
  sync/.style={arr, dash pattern=on 2.8pt off 1.8pt, draw=archGraph!85!black},
  event/.style={draw=archGraph, fill=archGraph!10, rounded corners=2pt,
    align=center, inner xsep=2pt, inner ysep=2pt,
    font=\fontsize{9.8}{11.0}\selectfont,
    minimum width=3.18cm, minimum height=0.50cm},
  event2/.style={event, minimum height=0.84cm},
  aevent/.style={event, fill=archGraph!28, minimum height=0.84cm},
  leg/.style={font=\fontsize{9.8}{10.8}\selectfont, text=black!80, inner sep=0pt},
  eqs/.style={anchor=north, inner sep=0pt},
  nm/.style={anchor=base east, inner sep=0pt, yshift=-0.9ex, font=\fontsize{8.8}{10.4}\selectfont},
  ty/.style={anchor=base west, inner sep=0pt, yshift=-0.9ex, text=black!70, font=\fontsize{8.8}{10.4}\selectfont},
  ex/.style={anchor=base west, inner sep=0pt, yshift=-0.9ex, font=\fontsize{8.8}{10.4}\selectfont},
  row/.style={anchor=center, inner sep=0pt, font=\fontsize{8.8}{10.4}\selectfont}
]
  \begin{scope}
    \clip[rounded corners=3pt] (0, 0) rectangle (11.00, 8.66);
    \fill[archGraph!3] (0, 0) rectangle (11.00, 8.66);
    \fill[archGraph!17] (0, 0) rectangle (11.00, 0.48);
    \fill[archGraph!17] (0, 0) rectangle (0.54, 8.66);
  \end{scope}
  \draw[archGraph, rounded corners=3pt] (0, 0) rectangle (11.00, 8.66);
  \node[hd] at (0.27, 0.24) {(a)};
  \node[spine] at (0.27, 4.57) {Event graph IR};
  \node[hd] at (2.27, 0.24) {Producer};
  \node[hd] at (5.77, 0.24) {TMA unit (async)};
  \node[hd] at (9.27, 0.24) {Consumer};

  \node[event2] (pexp) at (2.27, 1.02)
    {expect\_tx \texttt{full}\\[0.5pt]\evprop{(+128B)}};
  \node[event2] (pissue) at (2.27, 2.14)
    {copy to $B[1]$\\[0.5pt]\evprop{(issue)}};
  \node[event2] (pwrite) at (2.27, 3.26)
    {write $B[0]\gets x$\\[0.5pt]\evprop{proxy: generic}};
  \node[event] (pfull) at (2.27, 4.19) {arrive \texttt{full}};
  \node[event] (pwait) at (2.27, 4.93) {wait \texttt{done}};
  \node[event] (pret) at (2.27, 7.05) {wait-return \texttt{done}};
  \node[event] (pread) at (2.27, 7.79) {$r\gets\mathrm{read}\ Y[0]$};

  \node[aevent] (aeff) at (5.77, 2.14)
    {write $B[1]\gets z$\\[0.5pt]\evprop{(effect, proxy: async)}};
  \node[aevent] (acomp) at (5.77, 3.26)
    {complete\_tx \texttt{full}\\[0.5pt]\evprop{(completion, $-$128B)}};

  \node[event] (cwait) at (9.27, 1.02) {wait \texttt{full}};
  \node[event] (cret) at (9.27, 4.19) {wait-return \texttt{full}};
  \node[event2, minimum height=0.80cm] (creads) at (9.27, 5.09)
    {$p\gets\mathrm{read}\ B[0]$\\$w\gets\mathrm{read}\ B[1]$};
  \node[event2, minimum height=0.80cm] (cwrites) at (9.27, 6.15)
    {write $Y[0]\gets y$\\write $Y[1]\gets\widetilde g(w)$};
  \node[event] (cdone) at (9.27, 7.05) {arrive \texttt{done}};

  \foreach \s/\t in {
    pexp/pissue, pissue/pwrite, pwrite/pfull, pfull/pwait, pwait/pret,
    pret/pread, pissue/aeff, aeff/acomp,
    cwait/cret, cret/creads, creads/cwrites, cwrites/cdone}
    \draw[arr] (\s) -- (\t);
  \draw[sync] (pfull) -- (cret);
  \draw[sync] (acomp.south east) -- (cret.north west);
  \draw[sync] (cdone) -- (pret);

  \node[draw=archGraph!45, fill=white, rounded corners=2.5pt, align=center,
    font=\fontsize{9.8}{11.2}\selectfont, text=black!82, inner sep=3.5pt,
    text width=3.02cm] at (5.77, 5.62)
    {Thread continues from\\ \evprop{issue}, unordered with\\ \evprop{effect}; sync waits on\\ \evprop{completion}.};

  \draw[archGraph!30] (0.68, 8.18) -- (10.86, 8.18);
  \draw[arr] (0.76, 8.42) -- (1.22, 8.42);
  \node[leg, anchor=west] at (1.30, 8.42) {Causal order (${\dep}$)};
  \draw[sync] (4.36, 8.42) -- (4.82, 8.42);
  \node[leg, anchor=west] at (4.90, 8.42) {Barrier sync};
  \node[draw=archGraph, fill=archGraph!28, rounded corners=1.5pt,
    minimum width=0.38cm, minimum height=0.24cm, inner sep=0pt]
    at (7.28, 8.42) {};
  \node[leg, anchor=west] at (7.56, 8.42) {Async engine event};

  \begin{scope}
    \clip[rounded corners=3pt] (11.24, 0) rectangle (21.78, 8.66);
    \fill[archExpr!3] (11.24, 0) rectangle (21.78, 8.66);
    \fill[archExpr!19] (11.24, 0) rectangle (21.78, 0.48);
    \fill[archExpr!19] (11.24, 0) rectangle (11.78, 8.66);
  \end{scope}
  \draw[archExpr!45] (16.12, 0) -- (16.12, 8.18);
  \draw[archExpr, rounded corners=3pt] (11.24, 0) rectangle (21.78, 8.66);
  \node[hd] at (11.51, 0.24) {(b)};
  \node[spine] at (11.51, 4.57) {Low-level typed expressions ($\Phi_{\mathrm{low}}$)};

  \node[hd] at (13.95, 0.24) {1. BitDelta decoding $2b-1$};
  \node at (13.95, 0.88)
    {$p=x:\mathsf{int}_{32}$,\quad bit index $s$};
  \draw[archExpr!45] (12.02, 1.22) -- (15.88, 1.22);
  \node[hd] at (18.95, 0.24) {2. GELU approximation $\widetilde g$};
  \node at (18.95, 0.88)
    {$z:\mathsf{fp}_{\mathrm{FP32}}$,\quad $w=z$};
  \draw[archExpr!45] (16.36, 1.22) -- (21.54, 1.22);
  \fill[archExpr!11, draw=archExpr, rounded corners=2pt] (12.25, 1.56) rectangle (15.65, 2.16);
  \node[row] (bd0) at (13.95, 1.86) {$Y[0]$\textcolor{black!70}{${:}\,\mathsf{fp}_{\mathrm{FP16}}$}\;${=}\;y$};
  \fill[archExpr!11, draw=archExpr, rounded corners=2pt] (12.25, 2.51) rectangle (15.65, 3.11);
  \node[row] (bd1) at (13.95, 2.81) {$y$\textcolor{black!70}{${:}\,\mathsf{fp}_{\mathrm{FP16}}$}\;${=}\;\mathsf{sub}(d,1)$};
  \fill[archExpr!11, draw=archExpr, rounded corners=2pt] (12.25, 3.46) rectangle (15.65, 4.06);
  \node[row] (bd2) at (13.95, 3.76) {$d$\textcolor{black!70}{${:}\,\mathsf{fp}_{\mathrm{FP16}}$}\;${=}\;\mathsf{mul}(f,2)$};
  \fill[archExpr!11, draw=archExpr, rounded corners=2pt] (12.25, 4.41) rectangle (15.65, 5.01);
  \node[row] (bd3) at (13.95, 4.71) {$f$\textcolor{black!70}{${:}\,\mathsf{fp}_{\mathrm{FP16}}$}\;${=}\;\mathsf{cvt}(b)$};
  \fill[archExpr!11, draw=archExpr, rounded corners=2pt] (12.25, 5.36) rectangle (15.65, 5.96);
  \node[row] (bd4) at (13.95, 5.66) {$b$\textcolor{black!70}{${:}\,\mathsf{int}_{32}$}\;${=}\;\mathsf{and}(r,1)$};
  \fill[archExpr!11, draw=archExpr, rounded corners=2pt] (12.25, 6.31) rectangle (15.65, 6.91);
  \node[row] (bd5) at (13.95, 6.61) {$r$\textcolor{black!70}{${:}\,\mathsf{int}_{32}$}\;${=}\;\mathsf{ashr}(p,s)$};
  \fill[archExpr!11, draw=archExpr, rounded corners=2pt] (16.52, 1.56) rectangle (21.38, 2.16);
  \node[row] (ge0) at (18.95, 1.86) {$Y[1]$\textcolor{black!70}{${:}\,\mathsf{fp}_{\mathrm{FP32}}$}\;${=}\;\mathsf{mul}(h,\mathsf{add}(t,1))$};
  \fill[archExpr!11, draw=archExpr, rounded corners=2pt] (16.52, 2.51) rectangle (20.10, 3.11);
  \node[row] (ge1) at (18.31, 2.81) {$h$\textcolor{black!70}{${:}\,\mathsf{fp}_{\mathrm{FP32}}$}\;${=}\;\mathsf{mul}(z,0.5)$};
  \fill[archExpr!11, draw=archExpr, rounded corners=2pt] (16.52, 3.46) rectangle (21.38, 4.06);
  \node[row] (ge2) at (18.95, 3.76) {$t$\textcolor{black!70}{${:}\,\mathsf{fp}_{\mathrm{FP32}}$}\;${=}\;\mathtt{tanh.approx.f32}(q)$};
  \fill[archExpr!11, draw=archExpr, rounded corners=2pt] (16.52, 4.41) rectangle (21.38, 5.01);
  \node[row] (ge3) at (18.95, 4.71) {$q$\textcolor{black!70}{${:}\,\mathsf{fp}_{\mathrm{FP32}}$}\;${=}\;\mathsf{mul}(0.797885,u)$};
  \fill[archExpr!11, draw=archExpr, rounded corners=2pt] (16.52, 5.36) rectangle (21.38, 5.96);
  \node[row] (ge4) at (18.95, 5.66) {$u$\textcolor{black!70}{${:}\,\mathsf{fp}_{\mathrm{FP32}}$}\;${=}\;\mathsf{fma}(0.044715,z_3,z)$};
  \fill[archExpr!11, draw=archExpr, rounded corners=2pt] (16.52, 6.31) rectangle (21.38, 6.91);
  \node[row] (ge5) at (18.95, 6.61) {$z_3$\textcolor{black!70}{${:}\,\mathsf{fp}_{\mathrm{FP32}}$}\;${=}\;\mathsf{mul}(z_2,z)$};
  \fill[archExpr!11, draw=archExpr, rounded corners=2pt] (16.52, 7.26) rectangle (21.38, 7.86);
  \node[row] (ge6) at (18.95, 7.56) {$z_2$\textcolor{black!70}{${:}\,\mathsf{fp}_{\mathrm{FP32}}$}\;${=}\;\mathsf{mul}(z,z)$};
  \draw[arr] (13.95, 2.16) -- (13.95, 2.51);
  \draw[arr] (13.95, 3.11) -- (13.95, 3.46);
  \draw[arr] (13.95, 4.06) -- (13.95, 4.41);
  \draw[arr] (13.95, 5.01) -- (13.95, 5.36);
  \draw[arr] (13.95, 5.96) -- (13.95, 6.31);
  \draw[arr] (18.95, 6.91) -- (18.95, 7.26);
  \draw[arr] (18.95, 5.96) -- (18.95, 6.31);
  \draw[arr] (18.95, 5.01) -- (18.95, 5.36);
  \draw[arr] (18.95, 4.06) -- (18.95, 4.41);
  \draw[arr] (18.31, 2.16) -- (18.31, 2.51);
  \draw[arr] (20.74, 2.16) -- (20.74, 3.46);
  \draw[archExpr!30] (11.92, 8.18) -- (21.64, 8.18);
  \draw[arr] (12.02, 8.42) -- (12.48, 8.42);
  \node[leg, anchor=west] at (12.56, 8.42) {Uses (inputs $p$, $z$ omitted)};
\end{tikzpicture}%
}
\caption{Event graph (a) and low-level typed expressions
$\Phi_{\mathrm{low}}$ (b) for a packed BitDelta word $x$ and a GELU
input $z$~\cite{nvidiaPtxIsa}. The copy
into $B[1]$ is asynchronous: the producer only issues it, and its
effect and completion (shaded) run on the TMA unit.}
\label{fig:shared-ir}
\end{figure*}

%% file: sections/design-overview.tex
\section{\sys Design Overview}
\label{sec:overview}
\label{sec:system-architecture}
\sys verifies a kernel with deterministic semantics against a
user-provided mathematical specification for a fixed \emph{launch
configuration}, the grid and block dimensions and on-chip memory sizes,
and a fixed \emph{input}: concrete scalar arguments, such as shapes,
strides, and buffer addresses, with symbolic tensor contents.
Its architecture mirrors LLVM's separation of frontends from shared IR
passes~\cite{lattner2004llvm} in the reverse direction: \sys
\emph{lifts} NVIDIA PTX, AMD assembly, and Trainium's NKI.ISA into
a common representation for verification.

Figure~\ref{fig:arch} summarizes the pipeline. Frontends
(\S\ref{sec:design-frontends}) symbolically execute a kernel into an
event graph (\S\ref{sec:shared-graph-overview}) and typed expressions
(\S\ref{sec:model-expr}). Graph checks
(\S\ref{sec:planned-graph-checks}) establish that all valid hardware
schedules produce the same result. Progressive lifting
(\S\ref{sec:lifting-overview}) recovers higher-level expressions, which
solver backends compare against the specification to reach a verdict
(\S\ref{sec:backends-overview}).
Figure~\ref{fig:shared-ir} shows the graph and expressions for a
miniature fused GEMM (\S\ref{sec:introduction}) and BitDelta's bit decoding.

\subsection{Frontends and Symbolic Execution}
\label{sec:design-frontends}
\label{sec:frontends-overview}
\para{Frontend requirements.}
Supporting a new ISA requires only a frontend that executes kernels
under that ISA's execution model (\S\ref{sec:frontends}). Each
frontend accepts a kernel at the assembly level or the lowest exposed
interface, such as NKI.ISA on Trainium, along with its input values
and launch configuration. It implements no verification passes.
Instead, it drives the \emph{shared arithmetic unit} for typed
expressions and the shared event-graph API for concurrency and ISA
rules (Figure~\ref{fig:arch}).

\para{Arithmetic expressions.}
Frontends evaluate kernels on symbolic inputs~\cite{driscoll2026volta}
through the shared arithmetic unit to build typed expressions
(Figure~\ref{fig:arch}, \S\ref{sec:model-expr}). Sharing this unit
avoids duplicated arithmetic logic across ISAs and decouples symbolic
reasoning in progressive lifting (\S\ref{sec:lifting-overview}) from
ISA decoding.
As values flow through registers and memory, it preserves the
operations, types, and bit widths needed for lifting. During
simulation, frontends report deadlocks when no thread can make
progress and enforce a configurable step bound against nonterminating
kernels; frontend errors abort verification.

\para{Event graph.}
Using the shared event-graph API (\S\ref{sec:shared-graph-overview}),
frontends record memory accesses, synchronization, and asynchronous
operations as events and declare ISA-specific ordering, visibility,
and lifetime obligations checked in \S\ref{sec:planned-graph-checks}.

\subsection{Event Graph}
\label{sec:shared-graph-overview}

A GPU kernel can execute in exponentially many thread interleavings,
yet \sys verifies all of them from one symbolic simulation by lowering
the kernel into a shared directed acyclic \emph{event graph} of
events, causal edges, counting barriers, and check keys.
Figure~\ref{fig:shared-ir}(a) illustrates this graph for a producer
filling $B[0]$ with a store and $B[1]$ with an asynchronous copy while
a consumer waits before reading them.

\para{Events, causal edges, and barriers.}
Each vertex is an \emph{event} representing one operation of an
executed instruction, such as a memory read or write, a fence, a
barrier update or wait, or a resource allocation, recording the memory
locations it reads and writes. The graph has two ordering
layers. Solid edges record
\emph{causal order} ${\dep}$, collapsing
every statically guaranteed order, including program order,
asynchronous unit dependencies, hardware FIFO order, and compiler
dependencies, into one relation shared across all three ISAs
(Appendix~\ref{sec:model-targets}). Across threads, because
multi-generation barriers cannot be wired into ${\dep}$ before proving
generation stability, \emph{counting barriers} advance through
\emph{generations} of update and wait events so each wait returns once
its target generation completes, as when \texttt{arrive full} and the
copy's completion release \texttt{wait-return full}. When
Section~\ref{sec:planned-barrier-checks} certifies
\emph{well-synchronization} across schedules
(Definition~\ref{def:gen}), dashed barrier edges and ${\dep}$ fix
the second layer, one partial \emph{execution order}
$\ltExec$ (Definition~\ref{def:order}) for race checks
(\S\ref{sec:planned-memory-checks}).

\para{Asynchronous instructions.}
This graph naturally models asynchronous instructions, which execute
on a separate hardware unit without blocking their issuing thread. The
frontend splits each asynchronous instruction into three events
ordered by ${\dep}$, as for the TMA copy into $B[1]$ in
Figure~\ref{fig:shared-ir}(a), namely its \emph{issue} by the thread,
its \emph{memory effect} on the unit, and its \emph{completion}.
Because the thread's next event, writing $B[0]$, follows the issue
rather than the effect along ${\dep}$, the memory effect stays
unordered with subsequent thread operations until a barrier observes
the completion, releasing \texttt{wait-return full} and the consumer's
read of $B[1]$.

\begin{figure*}[t]
\centering
\resizebox{\textwidth}{!}{\input{figures/barrier-early-reset}}
\caption{Failure examples for the graph checks:
(a)~early barrier reset caught by \textsc{Prefix} (\S\ref{sec:planned-barrier-checks}, \S\ref{sec:planned-custom-checks}),
(b)~write--write race (\S\ref{sec:planned-memory-checks}), and
(c)~proxy-fence and resource-lifetime violations caught by \textsc{Through} and \textsc{Between} (\S\ref{sec:planned-custom-checks}).}
\label{fig:graph-check-failures}
\label{fig:barrier-early-reset}
\end{figure*}
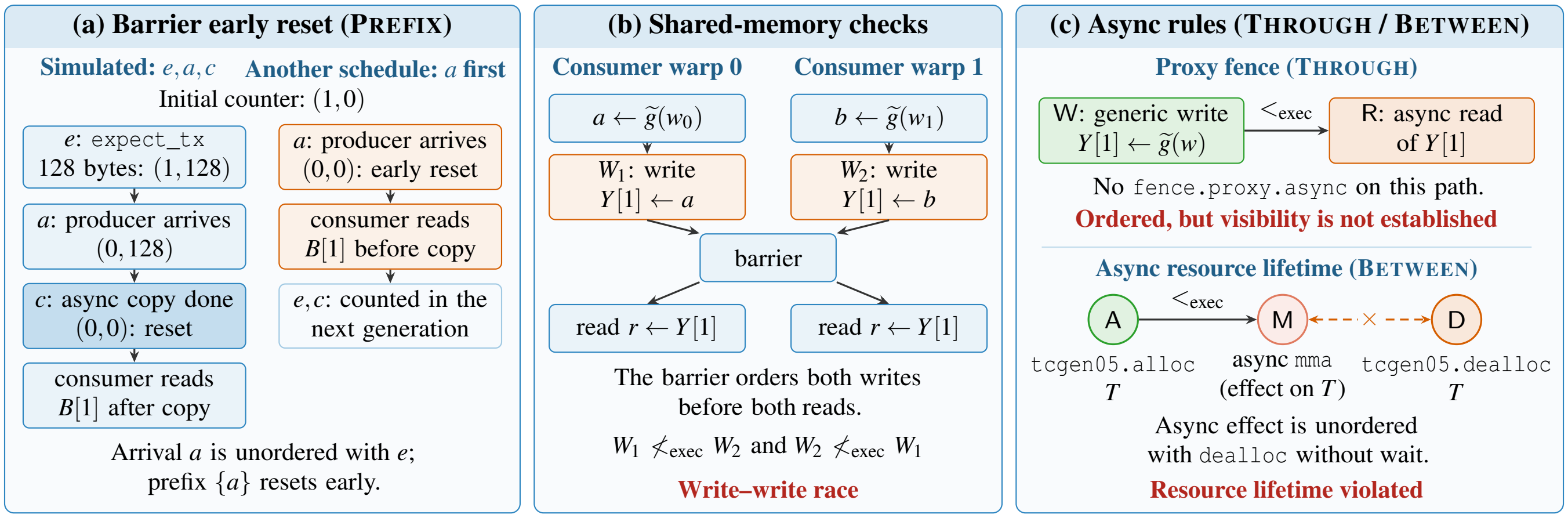

\para{Check-key API.}
Execution order $\ltExec$ does not enforce ISA-specific rules such as
cross-proxy visibility, resource lifetimes, or non-monotonic barrier
protocols (Figure~\ref{fig:graph-check-failures}(a,c)). Frontends
express them through two graph operations.
\begin{itemize}[nosep,leftmargin=*]
  \item $\textit{keys} \gets \texttt{add\_check}(\textit{kind}, \textit{scope})$
  registers a builtin check and returns keys bound to its roles, such
  as $(k_{\mathrm{start}}, k_{\mathrm{eff}}, k_{\mathrm{end}})$.
  \item $\texttt{label}(e, k)$ binds emitted event vertex $e$ to key
  $k$.
\end{itemize}
Frontends write only these calls and zero verification code, while the
shared checker inspects no ISA instructions and enforces each check
directly on its bound vertices (\S\ref{sec:planned-custom-checks}).

\subsection{Typed Expression IR}
\label{sec:model-expr}
\label{sec:ir-lifting}

\sys decouples the lifting problem from the ISA through a type-preserving intermediate representation.
This is possible because: (1) the graph checks establish the absence of race conditions (\S\ref{sec:shared-graph-overview}), and (2) nondeterministic behavior is out of scope (\S\ref{sec:limits}).
An expression in this representation is a tree whose leaves are
constants and input variables, one per input tensor element, and
whose nodes are operations annotated with their operand and result
types (Figure~\ref{fig:shared-ir}(b)). Besides usual operations,
$\mathsf{merge}$ assembles lanes into one word and
$\mathsf{extract}_i$ projects lane~$i$. Each kernel has two
expressions in this representation. The \emph{low-level expression} $\Phi_{\mathrm{low}}$
(Figure~\ref{fig:shared-ir}(b)) is the one that the frontend builds
using the arithmetic unit: one
expression per kernel output, made of the bit-level operations that
the instructions perform. The arithmetic unit takes care of typing
and storage for every frontend: it infers each value's type and
width, and records the expression held by each register and memory
location, so a load at another width returns typed lanes
($\mathsf{merge}$, $\mathsf{extract}$) rather than raw bits. The
\emph{lifted expression} $\Phi$
describes the same outputs with mathematical operators, obtained by
lifting $\Phi_{\mathrm{low}}$ (\S\ref{sec:lifting-overview}).

\subsection{Solver Backends and Verdict}
\label{sec:design-functional-proofs}
\label{sec:backends-overview}
\label{sec:verdict-overview}

The user provides a \emph{specification} $\Psi$, a mathematical
function of the kernel's inputs such as $\mathrm{GELU}(AB)$ for the
fused GEMM, and a \emph{tolerance} $\varepsilon(x) \ge 0$. Kernel
outputs can differ from $\Psi$ due to both floating-point rounding
error and mathematical approximations over the reals $\R$
(\S\ref{sec:gaps}). Following prior kernel
verifiers~\cite{driscoll2026volta,costa2026aicompiler,gargary2026resolve},
\sys models floating-point operations as exact real arithmetic,
omitting rounding error (\S\ref{sec:limits}). As such, \sys
checks only the mathematical approximation directly against
$\varepsilon(x)$, with $\varepsilon = 0$ requesting exact equivalence.
For every valid input $x$, the solvers must prove the legality guard
(\S\ref{sec:planned-graph-theorem}), the lifting conditions
(\S\ref{sec:lifting-overview}), and
\[
\|\Phi(x)-\Psi(x)\|_\infty \le \varepsilon(x) \quad \text{over } \R.
\]
The general obligation adds a lifting error bound $\Delta \ge 0$ to
the left side (Appendix~\ref{app:lifting}). Our implementation treats
lifting substitutions as exact, so $\Delta = 0$
(\S\ref{sec:lifting-overview}).

\para{Solvers.}
A configurable policy invokes either solver directly or in sequence
without changing this obligation. By the default policy motivated by the verification costs in
\S\ref{sec:approximation-kernels}: \sys first runs Volta's
canonicalization procedure~\cite{driscoll2026volta} to check exact
equivalence via canonical forms. If that is inconclusive, \sys
translates the obligation, including its guards and tolerance, into a
Lean theorem for an LLM agent to prove, leaving it unresolved unless
Lean accepts it.

\para{Verdict.}
Verification ends in one of three verdicts. \sys returns
\textsc{Accept} only when every instruction is checked, all graph
checks pass, and a solver proves the obligation. Provided the frontend
models the ISA faithfully and the lifting rules and solvers are sound,
\textsc{Accept} guarantees that on every valid input, every schedule
finishes without violating the legality guard and matches $\Psi$
within tolerance $\varepsilon$ over $\R$ (Theorem~\ref{lem:policy},
Appendix~\ref{app:pipeline}). Any remaining soundness gap therefore
lies in unchecked modeling assumptions such as idealized reals, exact
substitutions, or ISA models (\S\ref{sec:limits}).

\sys returns \textsc{Reject} when a graph check fails, or when it
finds a valid input violating the legality guard or the tolerance on
$\Phi_{\mathrm{low}}$. Only such a counterexample certifies a
violation, and even where unchecked assumptions weaken \textsc{Accept},
violations found under the model still expose real bugs. Otherwise,
\sys returns \textsc{Unknown} whenever it cannot decide, such as when
an instruction goes unchecked or the solvers cannot resolve the
obligation or its lifting conditions. Checkable gaps therefore limit coverage, not soundness.

\subsection{Limitations}
\label{sec:limits}
\label{sec:ptx-undefined}

\para{Checked scope limits.}
Under a fixed launch configuration, the event graph must be static, so
instruction instances, memory addresses, and synchronization cannot
depend on input values. Input-dependent branches are supported only
when both arms compute pure register arithmetic and reconverge into
\texttt{if} or select expressions without altering the graph.
Data-dependent loop bounds and indirect memory accesses are
unsupported, and \sys does not mitigate path explosion across nested
symbolic branches. Atomics
and nondeterministic instructions are out of scope. Schedule-dependent
values may enter only through memory reads checked for races and
cannot drive branches or graph construction, ruling out probes and
registers such as \texttt{\%clock}, general
\texttt{try\_wait}/\texttt{test\_wait} branching, or CLC
work-stealing. Benign data races, such as
concurrent writes of the same value without synchronization, are
conservatively rejected.

\para{Unchecked modeling assumptions.}
Following Volta~\cite{driscoll2026volta}, idealized-real arithmetic
omits IEEE-754 rounding, NaNs, infinities, overflow, and subnormals,
so finite-precision guarantees require separate evaluation-error
bounds. Extending verification to precision-reducing
quantization, such as lowering FP8 to FP4, and rounding-error
propagation across conversions remains future work. Each run simulates
one execution block, defaulting to CTA~0 in
a single-CTA cluster on PTX, one workgroup on AMD, or one core on
Trainium. \sys neither checks cross-block
interactions nor verifies that unsimulated blocks produce isomorphic
event graphs. Simulating other blocks, such as boundary
tiles, and checking conflict-free global accesses extend directly,
whereas inter-block and multi-kernel synchronization remain future
work. Target-specific modeling assumptions, including
PTX-to-native compilation, PTX weak-memory transitivity, and
Trainium's compiler ordering, are detailed in
Appendices~\ref{app:ptx}--\ref{app:trainium-assumptions}.

%% file: figures/barrier-early-reset.tex
\definecolor{archFrontend}{HTML}{E07A5F}%
\definecolor{archGraph}{HTML}{2E86C1}%
\definecolor{archVerdict}{HTML}{2CA02C}%
\definecolor{liftReject}{HTML}{D55E00}%
\definecolor{failText}{HTML}{B3261E}%
\def\failpanel#1#2#3{%
  \begin{scope}
    \clip[rounded corners=3pt] (#1, 0) rectangle (#2, 5.75);
    \fill[archGraph!3] (#1, 0) rectangle (#2, 5.75);
    \fill[archGraph!17] (#1, 0) rectangle (#2, 0.48);
  \end{scope}
  \draw[archGraph, rounded corners=3pt] (#1, 0) rectangle (#2, 5.75);
  \node[hd] at ({(#1+#2)/2}, 0.24) {#3};}%
\begin{tikzpicture}[
  x=1cm, y=-1cm, font=\footnotesize,
  ev/.style={draw=archGraph, fill=archGraph!10, rounded corners=2pt,
    align=center, text width=2.38cm, minimum height=0.68cm,
    inner sep=2pt},
  aev/.style={ev, fill=archGraph!28},
  bad/.style={draw=liftReject, fill=liftReject!9},
  hd/.style={font=\small\bfseries, align=center, inner sep=0pt},
  sub/.style={font=\footnotesize\bfseries, text=archGraph!70!black},
  note/.style={align=center, inner sep=1pt, text=black},
  fail/.style={note, text=failText, font=\footnotesize\bfseries},
  nx/.style={-{Stealth[length=3.6pt,width=3pt]}, semithick, draw=black!80},
  noord/.style={{Stealth[length=3.2pt,width=2.7pt]}-{Stealth[length=3.2pt,width=2.7pt]},
    semithick, dash pattern=on 2.8pt off 1.8pt, draw=liftReject},
  role/.style={circle, minimum size=0.56cm, inner sep=1pt, semithick},
  writecolor/.style={draw=archVerdict, fill=archVerdict!14},
  fencecolor/.style={draw=archFrontend, fill=archFrontend!14},
  readcolor/.style={draw=liftReject, fill=liftReject!14}
]
  \path[use as bounding box] (0,0) rectangle (17.66,5.75);
  \failpanel{0}{5.84}{(a) Barrier early reset (\textsc{Prefix})}
  \failpanel{6.00}{11.30}{(b) Shared-memory checks}
  \failpanel{11.46}{17.66}{(c) Async rules (\textsc{Through} / \textsc{Between})}

  \node[sub] at (1.40,0.72) {Simulated: $e,a,c$};
  \node[sub] at (4.20,0.72) {Another schedule: $a$ first};
  \node[note] at (2.92,1.08) {Initial counter: $(1,0)$};
  \node[ev] (e1) at (1.47,1.72)
    {$e$: \texttt{expect\_tx}\\128 bytes: $(1,128)$};
  \node[ev] (a1) at (1.47,2.62)
    {$a$: producer arrives\\$(0,128)$};
  \node[aev] (c1) at (1.47,3.52)
    {$c$: async copy done\\$(0,0)$: reset};
  \node[ev] (r1) at (1.47,4.42)
    {consumer reads\\$B[1]$ after copy};
  \foreach \u/\v in {e1/a1, a1/c1, c1/r1}
    \draw[nx] (\u) -- (\v);
  \node[ev, bad] (a2) at (4.37,1.72)
    {$a$: producer arrives\\$(0,0)$: early reset};
  \node[ev, bad] (r2) at (4.37,2.62)
    {consumer reads\\$B[1]$ before copy};
  \node[ev, draw=archGraph!45, fill=archGraph!4, text=black] (later) at (4.37,3.52)
    {$e,c$: counted in the\\next generation};
  \draw[nx] (a2) -- (r2);
  \draw[nx] (r2) -- (later);
  \node[note, text width=5.30cm] at (2.92,5.26)
    {Arrival $a$ is unordered with $e$;\\prefix $\{a\}$ resets early.};

  \node[sub] at (7.28,0.72) {Consumer warp 0};
  \node[sub] at (10.02,0.72) {Consumer warp 1};
  \begin{scope}[ev/.append style={text width=2.08cm, minimum height=0.54cm}]
    \node[ev] (input0) at (7.28,1.28) {$a\gets\widetilde g(w_0)$};
    \node[ev] (input1) at (10.02,1.28) {$b\gets\widetilde g(w_1)$};
    \node[ev, bad] (w1) at (7.28,2.06)
      {$W_1$: write $Y[1]\gets a$};
    \node[ev, bad] (w2) at (10.02,2.06)
      {$W_2$: write $Y[1]\gets b$};
    \node[ev, text width=1.40cm] (barrier) at (8.65,2.86) {barrier};
    \node[ev] (read0) at (7.28,3.66) {read $r\gets Y[1]$};
    \node[ev] (read1) at (10.02,3.66) {read $r\gets Y[1]$};
    \foreach \u/\v in {input0/w1, input1/w2}
      \draw[nx] (\u) -- (\v);
    \draw[nx] (w1.south) -- (barrier.north west);
    \draw[nx] (w2.south) -- (barrier.north east);
    \draw[nx] (barrier.south west) -- (read0.north);
    \draw[nx] (barrier.south east) -- (read1.north);
  \end{scope}
  \node[note, text width=5.20cm] at (8.65,4.62)
    {The barrier orders both writes\\before both reads.\\[3pt]
     $W_1\not<_{\mathrm{exec}} W_2$ and $W_2\not<_{\mathrm{exec}} W_1$};
  \node[fail] at (8.65,5.48) {Write--write race};

  \node[sub] at (14.525,0.72) {Proxy fence (\textsc{Through})};
  \node[ev, writecolor, text width=2.18cm, minimum height=0.66cm] (generic) at (12.88,1.42)
    {$\mathsf{W}$: generic write\\$Y[1]\gets\widetilde g(w)$};
  \node[ev, readcolor, text width=2.18cm, minimum height=0.66cm] (async) at (16.17,1.42)
    {$\mathsf{R}$: async read\\of $Y[1]$};
  \draw[nx] (generic) -- node[above, font=\footnotesize] {$<_{\mathrm{exec}}$} (async);
  \node[note, text width=5.70cm] at (14.525,2.08)
    {No \texttt{fence.proxy.async} on this path.};
  \node[fail] at (14.525,2.44) {Ordered, but visibility is not established};

  \draw[archGraph!30] (11.75,2.74) -- (17.30,2.74);

  \node[sub] at (14.525,3.00) {Async resource lifetime (\textsc{Between})};
  \node[role, writecolor] (talloc) at (12.56,3.56) {$\mathsf{A}$};
  \node[role, fencecolor] (tmma)   at (14.48,3.56) {$\mathsf{M}$};
  \node[role, readcolor]  (tfree)  at (16.45,3.56) {$\mathsf{D}$};
  \draw[nx] (talloc) -- node[above, font=\footnotesize] {$<_{\mathrm{exec}}$} (tmma);
  \draw[noord] (tmma) -- node[fill=archGraph!3, inner sep=0.5pt, text=liftReject]
    {$\times$} (tfree);
  \node[note] at (12.56,4.22) {\texttt{tcgen05.alloc}\\$T$};
  \node[note] at (14.48,4.22) {async \texttt{mma}\\(effect on $T$)};
  \node[note] at (16.45,4.22) {\texttt{tcgen05.dealloc}\\$T$};
  \node[note, text width=5.70cm] at (14.525,4.92)
    {Async effect is unordered\\with \texttt{dealloc} without wait.};
  \node[fail] at (14.525,5.48) {Resource lifetime violated};
\end{tikzpicture}%

%% file: sections/checks-and-lifting.tex
\section{Graph Checks}\label{sec:planned-graph-checks}

Rather than modeling racy weak-memory executions,
\sys takes a data-race-free (DRF)
approach~\cite{adve1990weak,lustig2019ptx} and runs three checks on
the event graph in order (Figure~\ref{fig:graph-check-failures}) so
one simulated schedule suffices for all executions. Two properties
ensure every schedule unfolds to this same graph: simulation checks
that emitted events and addresses depend neither on input values nor
on schedule-dependent values, which enter only through memory reads
(\S\ref{sec:limits}), and the barrier check
(\S\ref{sec:planned-barrier-checks}) proves that every schedule
matches the same arrivals to the same waits. On the resulting fixed
execution order, the shared-memory check
(\S\ref{sec:planned-memory-checks}) rules out unordered conflicting
accesses, and custom checks (\S\ref{sec:planned-custom-checks})
enforce ISA-specific visibility and lifetime rules. When all three
pass, the uniqueness theorem (\S\ref{sec:planned-graph-theorem})
guarantees that every hardware schedule computes the same result as
the simulated one.

\subsection{Barrier Checks}\label{sec:planned-barrier-checks}

Warp-specialized kernels, such as the fused GEMM of
\S\ref{sec:introduction}, split work between producer and consumer
warps and synchronize them through barriers reused across loop
iterations, where each reuse is a new
generation~\cite{sharma2015weft}. The first check establishes that the
kernel is \emph{well-synchronized}
(\S\ref{sec:shared-graph-overview}), meaning every schedule matches
the same updates with the same waits in each generation. For example,
suppose two producer warps each copy half of a tile and arrive at a
barrier expecting two arrivals before a consumer reads the tile.
Because barrier arrivals are non-blocking, the first producer can
advance to its next iteration and arrive twice before the second
arrives once; since the barrier counts arrivals rather than warps, it
releases the consumer to read the unwritten half in some schedules
only.
For countdown barriers, where every arrival decrements one counter,
Weft~\cite{sharma2015weft} rules this out from one simulation by
checking that each barrier's successive generations stay ordered,
which suffices because no proper subset of a generation's arrivals can
complete it.

When a barrier's updates can both increase and decrease its counter,
however, a proper subset of a generation's updates can complete it
early, requiring an extra custom check during barrier checking to fix
the execution order (\S\ref{sec:planned-custom-checks}).
Appendix~\ref{app:sync} defines $\textsc{WellSync}(P)$
(Algorithm~\ref{alg:certify}) and proves it necessary and sufficient
(Theorem~\ref{thm:stable}).

\begin{restatable}[Well-synchronization check]{theorem}{barriertheorem}\label{thm:stable}
$P$ is well-synchronized if and only if $\textsc{WellSync}(P)$ returns $\mathsf{true}$.
\end{restatable}
\begin{proof}
Deferred to Appendix~\ref{app:sync} and Appendix~\ref{app:cut}.
\end{proof}

\begin{table*}[t]
\centering
\footnotesize
\setlength{\tabcolsep}{4pt}
\begin{tabular}{@{}lllll@{}}
\toprule
Rule & Events (check keys) & Scope & Check & Requirement \\
\midrule
\textbf{Proxy fence} & generic write $\to$ \texttt{fence.proxy.async} $\to$ async read & address & \textsc{Through} & A fence lies on a path from write to read \\
\addlinespace[2pt]
\textbf{TMEM lifetime} & \texttt{tcgen05.alloc} $\to$ access $\to$ \texttt{tcgen05.dealloc} & allocation & \textsc{Between} & Accesses stay in a live alloc; no double alloc/free \\
\addlinespace[2pt]
\textbf{TMEM allocation} & \texttt{tcgen05.alloc} & CTA & \textsc{Ordered} & Allocations are mutually ordered in either direction \\
 & \texttt{tcgen05.alloc} $\to$ \texttt{relinquish\_alloc\_permit} & CTA & \textsc{Before} & Every allocation precedes the permit release \\
\addlinespace[2pt]
\textbf{Barrier lifetime} & \texttt{mbarrier.init} $\to$ use $\to$ \texttt{mbarrier.inval} & barrier & \textsc{Between} & Uses stay between init and inval; no double init/inval \\
\addlinespace[2pt]
\textbf{Barrier prefix} & \texttt{mbarrier} updates & generation & \textsc{Prefix} & No proper prefix reaches $(r, t) = (0, 0)$ \\
\bottomrule
\end{tabular}
\caption{Examples of PTX custom checks and the check keys attached to events (\textsc{Prefix} attaches counter deltas).}
\label{tab:ptx-custom-checks}
\end{table*}

\subsection{Shared-Memory Checks}\label{sec:planned-memory-checks}

Once the well-synchronization check succeeds, the barrier edges are
the same in every schedule. The next step is to ensure that every pair
of conflicting reads and writes is ordered, where two accesses
\emph{conflict} if they target the same location and at least one of
them is a write. \sys computes the transitive closure of the event
graph, which is the execution order $\ltExec$
(Definition~\ref{def:order}), and requires this closure to contain an
edge between the two accesses of every conflicting pair. An edge from
$a$ to $b$ means that $a$ must happen before $b$ in every schedule, so
$a$ is visible to $b$ once visibility rules hold
(\S\ref{sec:planned-custom-checks}).

Figure~\ref{fig:graph-check-failures}(b) shows two threads that write
different values to the same location $x$, meet at a barrier, and then
read $x$. The barrier orders both writes before both reads in the closure; in
particular, $W_2$ is ordered with Thread~0's read. The closure contains
no edge between $W_1$ and $W_2$ because the barrier does not order
the writes, so the check reports a write--write race.

Two conflicting accesses \emph{race} if two schedules execute them in
opposite orders, as the two writes do here.

\begin{restatable}[Race freedom]{theorem}{racetheorem}\label{thm:race}
Let $P$ be well-synchronized. $P$ has no race if and only if every pair of conflicting reads and writes is ordered by $\ltExec$.
\end{restatable}
\begin{proof}
Deferred to Appendix~\ref{app:races}.
\end{proof}

\subsection{Custom Checks}\label{sec:planned-custom-checks}

Well-synchronization and conflict ordering do not yet make a kernel
valid: each ISA imposes extra ordering obligations of its own. PTX
memory proxies are one example. Ordinary loads and stores use the
\emph{generic} proxy, whereas asynchronous engines such as TMA copies
and \texttt{tcgen05} operations use the \emph{async}
proxy~\cite{nvidiaPtxIsa}. The two proxies follow separate hardware
paths, so ordering a generic write before an async read in $\ltExec$
does not guarantee that the engine sees the written data: in
Figure~\ref{fig:graph-check-failures}(c), the write to $Y[1]$ precedes
the async read of $Y[1]$, yet the kernel is invalid because no
\texttt{fence.proxy.async} lies between them. Such obligations differ
across ISAs and change with each hardware generation, so \sys does
not build them into its graph checks.

\para{Builtin checks.}
Frontends invoke \texttt{add\_check} (\S\ref{sec:shared-graph-overview})
with five builtin checks over $\ltExec$ and
barrier updates, scoped to an address range, allocation, barrier, or
CTA, binding events to keys via \texttt{label}.
\begin{itemize}
  \item \textsc{Ordered}$(k)$ requires $a \ltExec b$ or $b \ltExec a$
  for every distinct pair $(a, b)$ labeled with $k$ in scope.
  \item \textsc{Before}$(k_1, k_2)$ requires $a \ltExec b$ for every
  $a$ labeled with $k_1$ and $b$ labeled with $k_2$ in scope.
  \item \textsc{Between}$(k_{\mathrm{start}}, k_{\mathrm{eff}}, k_{\mathrm{end}})$
  chains \textsc{Before} across a resource lifetime. At most one
  event $s$ carries $k_{\mathrm{start}}$ and one $d$ carries
  $k_{\mathrm{end}}$ in scope, requiring $s \ltExec e$ for every
  $k_{\mathrm{eff}}$ event $e$, plus $s \ltExec d$ and $e \ltExec d$
  if $d$ is present.
  \item \textsc{Through}$(k_1, k_{\mathrm{via}}, k_2)$ requires,
  whenever $a \ltExec b$ for $a$ labeled with $k_1$ and $b$ labeled
  with $k_2$ in scope, a path from $a$ to $b$ through $k_{\mathrm{via}}$
  events, such as a generic write reaching an async read through a
  proxy fence.
  \item \textsc{Prefix}$(\Delta r, \Delta t)$ applies to barriers
  whose updates can both increase and decrease the counter, requiring
  that no incomplete prefix\footnote{A \emph{prefix} of a generation
  is a set of its updates that contains every predecessor of each
  update it contains.} of a generation's updates reach zero and fire
  the barrier before the generation completes. Unlike the four checks
  above, it runs during barrier checking
  (\S\ref{sec:planned-barrier-checks}).
\end{itemize}

Decoupling vertex labels from shared solvers keeps algorithmic
complexity out of frontends and ISA logic out of the shared checker. An
ISA rule in an existing family needs only \texttt{add\_check} and
\texttt{label} calls in the frontend, while a new family adds one
reusable solver.

\begin{table}[b]
  \centering
  \footnotesize
  \begin{tabular}{@{}lcc@{}}
    \toprule
    \multicolumn{2}{c}{Frontend declaration} & Checker solver \\
    \cmidrule(lr){1-2} \cmidrule(l){3-3}
    Update & $(\Delta r,\Delta t)$ & Weight $w$ \\
    \midrule
    \texttt{arrive} & $(-1,0)$ & $-\lambda$ \\
    \texttt{expect\_tx} of $n$ bytes & $(0,+n)$ & $+n$ \\
    Completion of an $n$-byte copy & $(0,-n)$ & $-n$ \\
    \texttt{arrive.expect\_tx} of $n$ bytes & $(-1,+n)$ & $n-\lambda$ \\
    Recycle with $k$ expected arrivals & $(+k,0)$ & $+k\lambda$ \\
    \bottomrule
  \end{tabular}
  \caption{PTX \texttt{mbarrier} updates. The frontend declares only
  counter deltas $(\Delta r,\Delta t)$ and recycle count $k$; the
  checker translates them to scalar weights $w$ for min-cut.}
  \label{tab:barrier-weights}
\end{table}

\begin{figure*}[t]
\centering
\resizebox{\textwidth}{!}{\input{figures/lifting-examples}}
\caption{Four different types of lifting patterns as rewrites of typed
expression trees (arrows point from before to after lifting).}
\label{fig:lifting-examples}
\end{figure*}
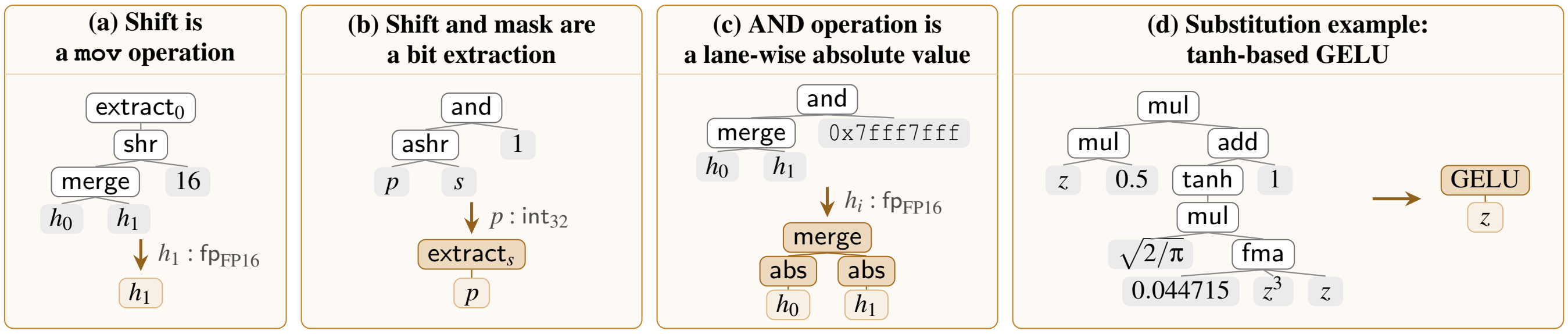

\para{Case study: solving \textsc{Prefix} by min-cut.}
\textsc{Prefix}, whose min-cut reduction we independently discovered
alongside SentryWard~\cite{wu2026sentryward}, illustrates how this
decoupling keeps complex graph algorithms out of the frontend. A PTX \texttt{mbarrier} tracks both
expected arrivals $r$ and expected transaction bytes
$t$~\cite{nvidiaPtxIsa}, where \texttt{arrive} decrements $r$,
\texttt{expect\_tx} adds a copy's size to $t$, copy completion
subtracts it, and the generation completes at $(r, t) = (0, 0)$.
Because $t$ rises and falls, a generation can fire early. In
Figure~\ref{fig:barrier-early-reset}(a), barrier \texttt{full} of
Figure~\ref{fig:shared-ir} starts at $(1, 0)$ waiting for arrival $a$
and a 128-byte copy ($e$, then $c$). The simulated schedule
$e, a, c$ completes after the copy, but nothing orders $a$ after $e$.
Running $a$ first reaches $(0, 0)$, releasing the consumer to read
$B[1]$ before the copy finishes and shifting $e$ and $c$ to the next
generation.

A generation can have exponentially many prefixes, yet the frontend
never reasons about them. It supplies only the initial count and each
update's counter delta $(\Delta r, \Delta t)$
(Table~\ref{tab:barrier-weights}), while the shared solver compiles
those deltas into a weighted DAG and solves it via max-flow/min-cut
independently of the ISA. Let
$\lambda$ be one more than the total bytes announced in the
generation, and weight each update $u$ by
$w(u) = \lambda \Delta r(u) + \Delta t(u)$. Then $\lambda r + t = 0$
exactly at completion, and a prefix $S$ shifts it by
$\sum_{u \in S} w(u)$. Testing whether any proper prefix reaches zero
early reduces to minimum-weight closure on the DAG (Lemma~\ref{lem:cut},
Appendix~\ref{app:cut}), solved via maximum
flow~\cite{hochbaum2001closure} in $O(nm)$ time per cut for $n$ nodes
and $m$ edges~\cite{orlin2013maxflow}, negligible for small
generations. In Figure~\ref{fig:barrier-early-reset}(a),
$\lambda = 129$, the recycle sets the counter to $129$, and $e$, $a$,
and $c$ have weights $+128$, $-129$, and $-128$. The minimum-weight
prefix $\{a\}$ reaches zero before $e$ and $c$ run, so the check
rejects the kernel. Ordering $e$ before $a$ or fusing them into
\texttt{arrive.expect\_tx} prevents it.

\para{Checks for PTX.}
Table~\ref{tab:ptx-custom-checks} lists the rules that the PTX
frontend declares (Appendix~\ref{app:ptx}). The \emph{proxy fence} and
\emph{barrier prefix} rules are motivated above. \emph{TMEM lifetime:} Blackwell tensor memory is
allocated in column blocks by \texttt{tcgen05.alloc} and freed by
\texttt{tcgen05.dealloc}, and PTX forbids accessing columns outside a
live allocation~\cite{nvidiaPtxIsa}, so every access must fall
between the two. \emph{TMEM allocation:} PTX constrains the sequence
of allocations in a CTA (their sizes may not increase) and forbids
allocating after \texttt{relinquish\_alloc\_permit}, so allocations
must be ordered with each other and precede the release.
\emph{Barrier lifetime:} an \texttt{mbarrier} is defined only between
\texttt{mbarrier.init} and \texttt{mbarrier.inval}, so every arrival,
wait, or tracked copy must fall between them.

AMD and Trainium need no proxy or lifetime rules beyond the
shared graph checks; Appendices~\ref{app:ptx-assumptions},
\ref{app:amd-modeling}, and~\ref{app:trainium-assumptions}
detail each target's lowering and assumptions.

\subsection{Uniqueness Theorem}\label{sec:planned-graph-theorem}

With the three checks of
\S\ref{sec:planned-barrier-checks}--\S\ref{sec:planned-custom-checks}
in place, no schedule can change which write any instruction reads or
violate an ISA rule, so \sys extracts the kernel's computation by
stepping through the single simulated schedule symbolically. Starting
with a symbolic variable for each kernel input, each instruction
combines its operand expressions into a typed expression for its
result and records any runtime legality condition (such as an
in-bounds address check) in the kernel's \emph{legality guard} $g_P$.
Input-independent conditions evaluate to constants
during simulation~\cite{costa2026aicompiler}; the remaining
input-dependent conditions stay in $g_P$ for the solver backends to
prove (\S\ref{sec:backends-overview}). At the end of the trace, the
expressions left in the output locations form the kernel's
\emph{low-level output expression} $\Phi_{\mathrm{low}}$
(\S\ref{sec:model-expr}).

\begin{restatable}[Uniqueness of symbolic expressions]{theorem}{symbolicevaluationtheorem}\label{thm:det}\label{cor:guards}
Let $P$ be a kernel's event graph, with output expression
$\Phi_{\mathrm{low}}$ and legality guard $g_P$ extracted from the
simulated schedule. If $P$ passes the barrier and shared-memory checks
(Theorems~\ref{thm:stable} and~\ref{thm:race}), every schedule of $P$
builds the same typed expression tree $\Phi_{\mathrm{low}}$; on every
input $x$, each schedule violates no guard if and only if $g_P(x)$
holds, and outputs $\Phi_{\mathrm{low}}(x)$.
\end{restatable}
\begin{proof}
Deferred to Appendix~\ref{app:symeval}.
\end{proof}

When $P$ also passes custom checks
(\S\ref{sec:planned-custom-checks}), every hardware execution
under our target model (Appendix~\ref{sec:model-targets}) follows a
schedule of $P$ and computes $\Phi_{\mathrm{low}}(x)$
whenever $g_P(x)$ holds.

\section{Expression Lifting}\label{sec:planned-expression-lifting}
\label{sec:challenge2-solution}
\label{sec:challenge2-contribution}
\label{sec:lifting-overview}

\emph{Progressive lifting} reconstructs the mathematical structure hidden by
the bit-level manipulations and numerical approximations described in
\S\ref{sec:gaps}, making optimized kernels easier to compare with their
reference specifications. We organize lifting into \emph{three phases}:
\emph{performance lifting}, \emph{type-aware lifting}, and
\emph{substitution lifting}. The first phase runs in the ISA-specific
frontend (\S\ref{sec:design-frontends}); the next two are shared
passes over the arithmetic unit's operations. Phase~2 produces the
higher-level expression $\Phi$, and Phase~3 applies algebraic
substitutions within that same representation. Their transformations are
\[
\text{Kernel}
\xrightarrow{1} \Phi_{\mathrm{low}}
\xrightarrow{2} \Phi
\xrightarrow{3} \Phi[p \mapsto q].
\]

\para{Phase 1: Performance lifting.}
The frontend builds the low-level output expression
$\Phi_{\mathrm{low}}$ from the ISA kernel, removing non-arithmetic
performance controls that do not affect the verified computation.
For example, PTX's
\texttt{.L1::evict\_last} hint favors retaining data in
cache~\cite{nvidiaPtxIsa}, while AMD CDNA4's non-temporal
(\texttt{NT}) bit indicates that data reuse is not
expected~\cite{amdCdna4Isa}. These hints disappear from
$\Phi_{\mathrm{low}}$ while the underlying loads remain represented
in the event graph; identifying them requires ISA-specific checks.

\para{Phase 2: Type-aware lifting.}
The second phase lifts $\Phi_{\mathrm{low}}$ to a higher-level
expression $\Phi$ in the typed numerical IR, using types and
encodings to recover the numerical operations behind bitwise instructions.
Figure~\ref{fig:lifting-examples} gives concrete rewrites, each possible
only because the operand's underlying type is known, and
Appendix~\ref{app:lifting} provides a table of type-aware rewrites.
Clearing or toggling the top bit is an absolute value or a
negation because it is the FP32 sign bit; on an integer
it is neither. Masking both halves of a word is a
lane-wise absolute value only if the word packs two FP16 lanes; on
one FP32 value it clears a mantissa bit. A right shift by the lane
width moves the upper lane down unchanged; on an integer it divides by
a power of two. A shift and a one-bit mask extract one bit
only for shifts below the word's width.

\sys contains around 80 such rewrites. All are generic: each is stated
over a type, an encoding, or a byte layout, and none names a kernel or
an ISA. BitDelta has no rule of its own; its decoding is bit extraction
followed by ordinary arithmetic.

\para{Phase 3: Substitution lifting.}
Phase~3 replaces each matched numerical pattern $p$ in $\Phi$ with a
mathematical operator $q$ via $\Phi \leftarrow \Phi[p \mapsto q]$.
These algebraic substitutions operate on the numerical meaning
recovered in Phase~2, matching patterns over $\R$ independently of
machine types and encodings.

For example, the fused GEMM's $\tanh$-based GELU formula
(\S\ref{sec:sigmoid-challenge}) is replaced by a single GELU operator
under the chosen approximation model
(Figure~\ref{fig:lifting-examples}(d)), yielding $\mathrm{GELU}(AB)$.
In the figure, $z^3$ abbreviates $\mathsf{mul}(\mathsf{mul}(z,z),z)$
and $\mathsf{tanh}$ denotes \texttt{tanh.approx.f32}.
Because these patterns recur, reusable rewrites avoid a new Lean proof
per occurrence (\S\ref{sec:approximation-kernels}). Since
substitutions are treated as exact (\S\ref{sec:backends-overview}),
the bounds in Table~\ref{tab:approximation-times} come from direct
Lean proofs of its kernels.

%% file: figures/lifting-examples.tex
\definecolor{archExpr}{HTML}{C28225}%
\begin{tikzpicture}[
  x=1cm, y=-1cm, font=\fontsize{8.8}{10.2}\selectfont,
  card/.style={rounded corners=3pt, draw=archExpr, fill=archExpr!4},
  rule/.style={draw=archExpr!35},
  hd/.style={font=\fontsize{8.8}{10.2}\selectfont\bfseries, align=center, inner sep=0pt},
  n/.style={rounded corners=2.5pt, inner xsep=3.2pt, inner ysep=0pt,
    minimum height=0.35cm, minimum width=0.42cm,
    text height=1.45ex, text depth=0.4ex},
  op/.style={n, draw=black!55, fill=white},
  lf/.style={n, fill=black!8},
  rop/.style={n, draw=archExpr!85!black, fill=archExpr!30},
  rlf/.style={n, draw=archExpr!55, fill=archExpr!12},
  ed/.style={draw=black!45, line width=0.45pt},
  red/.style={draw=archExpr!80!black, line width=0.45pt},
  rw/.style={-{Stealth[length=5.5pt,width=5pt]}, line width=1pt,
    draw=archExpr!75!black},
  ty/.style={font=\fontsize{8.5}{9.8}\selectfont, text=black!70, inner sep=0pt}
]
  \path[use as bounding box] (0,0) rectangle (18.58,3.88);

  \draw[card] (0.02,0.02) rectangle (3.37,3.86);
  \draw[rule] (0.02,0.84) -- (3.37,0.84);
  \begin{scope}[xshift=0.02cm]
    \node[hd] at (1.675,0.42) {(a) Shift is\\a \texttt{mov} operation};
    \node[op] (aex) at (1.62,1.24) {$\mathsf{extract}_0$};
    \node[op] (ash) at (1.62,1.68) {$\mathsf{shr}$};
    \node[op] (apk) at (1.08,2.12) {$\mathsf{merge}$};
    \node[lf] (a16) at (2.18,2.12) {$16$};
    \node[lf] (ah0) at (0.68,2.56) {$h_0$};
    \node[lf] (ah1) at (1.48,2.56) {$h_1$};
    \foreach \u/\v in {aex/ash, ash/apk, ash/a16, apk/ah0, apk/ah1}
      \draw[ed] (\u.south) -- (\v.north);
    \draw[rw] (1.62,2.80) -- (1.62,3.18);
    \node[ty, anchor=west] at (1.82,2.99)
      {$h_1 : \mathsf{fp}_{\mathrm{FP16}}$};
    \node[rlf] (aoh) at (1.62,3.44) {$h_1$};
  \end{scope}

  \draw[card] (3.55,0.02) rectangle (7.60,3.86);
  \draw[rule] (3.55,0.84) -- (7.60,0.84);
  \begin{scope}[xshift=3.55cm]
    \node[hd] at (2.025,0.42) {(b) Shift and mask are\\a bit extraction};
    \node[op] (ban) at (2.025,1.24) {$\mathsf{and}$};
    \node[op] (bsh) at (1.475,1.68) {$\mathsf{ashr}$};
    \node[lf] (b1)  at (2.575,1.68) {$1$};
    \node[lf] (bp)  at (1.075,2.12) {$p$};
    \node[lf] (bs)  at (1.875,2.12) {$s$};
    \foreach \u/\v in {ban/bsh, ban/b1, bsh/bp, bsh/bs}
      \draw[ed] (\u.south) -- (\v.north);
    \draw[rw] (2.025,2.36) -- (2.025,2.74);
    \node[ty, anchor=west] at (2.225,2.55)
      {$p : \mathsf{int}_{32}$};
    \node[rop] (bex) at (2.025,2.98) {$\mathsf{extract}_s$};
    \node[rlf] (bop) at (2.025,3.44) {$p$};
    \draw[red] (bex.south) -- (bop.north);
  \end{scope}

  \draw[card] (7.78,0.02) rectangle (11.83,3.86);
  \draw[rule] (7.78,0.84) -- (11.83,0.84);
  \begin{scope}[xshift=7.78cm]
    \node[hd] at (2.025,0.42)
      {(c) AND operation is\\a lane-wise absolute value};
    \node[op] (can) at (2.025,1.14) {$\mathsf{and}$};
    \node[op] (cpk) at (1.12,1.54) {$\mathsf{merge}$};
    \node[lf] (ccs) at (2.82,1.54) {\texttt{0x7fff7fff}};
    \node[lf] (ch0) at (0.72,1.94) {$h_0$};
    \node[lf] (ch1) at (1.52,1.94) {$h_1$};
    \foreach \u/\v in {can/cpk, can/ccs, cpk/ch0, cpk/ch1}
      \draw[ed] (\u.south) -- (\v.north);
    \draw[rw] (2.025,2.18) -- (2.025,2.54);
    \node[ty, anchor=west] at (2.225,2.36)
      {$h_i : \mathsf{fp}_{\mathrm{FP16}}$};
    \node[rop] (cmg) at (2.025,2.78) {$\mathsf{merge}$};
    \foreach \i/\x in {0/1.56, 1/2.49} {
      \node[rop] (ca\i) at (\x,3.18) {$\mathsf{abs}$};
      \node[rlf] (cr\i) at (\x,3.58) {$h_\i$};
      \draw[red] (cmg.south) -- (ca\i.north);
      \draw[red] (ca\i.south) -- (cr\i.north);
    }
  \end{scope}

  \draw[card] (12.01,0.02) rectangle (18.56,3.86);
  \draw[rule] (12.01,0.84) -- (18.56,0.84);
  \begin{scope}[xshift=11.91cm]
    \node[hd] at (3.375,0.42)
      {(d) Substitution example:\\tanh-based GELU};
    \node[op] (dm0) at (1.95,1.22) {$\mathsf{mul}$};
    \node[op] (dm1) at (1.12,1.66) {$\mathsf{mul}$};
    \node[op] (dad) at (2.78,1.66) {$\mathsf{add}$};
    \node[lf] (dz1) at (0.70,2.10) {$z$};
    \node[lf] (dhf) at (1.52,2.10) {$0.5$};
    \node[op] (dth) at (2.42,2.10) {$\mathsf{tanh}$};
    \node[lf] (d1)  at (3.22,2.10) {$1$};
    \node[op] (dm2) at (2.42,2.54) {$\mathsf{mul}$};
    \node[lf] (dal) at (1.74,2.98) {$\sqrt{2/\pi}$};
    \node[op] (dfm) at (3.08,2.98) {$\mathsf{fma}$};
    \node[lf] (dbe) at (2.10,3.42) {$0.044715$};
    \node[lf] (dz3) at (3.20,3.42) {$z^3$};
    \node[lf] (dz2) at (3.82,3.42) {$z$};
    \foreach \u/\v in {dm0/dm1, dm0/dad, dm1/dz1, dm1/dhf, dad/dth,
      dad/d1, dth/dm2, dm2/dal, dm2/dfm, dfm/dbe, dfm/dz3, dfm/dz2}
      \draw[ed] (\u.south) -- (\v.north);
    \draw[rw] (4.38,2.32) -- (4.96,2.32);
    \node[rop] (dog) at (5.72,2.10) {$\mathrm{GELU}$};
    \node[rlf] (doz) at (5.72,2.54) {$z$};
    \draw[red] (dog.south) -- (doz.north);
  \end{scope}
\end{tikzpicture}%

%% file: sections/implementation.tex
\section{Implementation}
\label{sec:frontends}

\para{Overview.}
\sys comprises 41{,}929 lines of Rust and 63 of Lean, excluding the
external crates that parse assembly into a usable representation
(31{,}843 lines) and will be released independently of \sys.
Line counts overstate frontend complexity. The three frontends are 49\%
of the code, yet each is just a long list of simple, independent
instruction cases that is easy to review. PTX (11{,}414 lines) handles
instruction modifiers, tensor operations, and asynchronous transfers;
AMD (7{,}290) tracks physical registers, active lanes, and explicit
waits; Trainium (1{,}723) emulates NKI.ISA tensor operations, excluding
native lowering. The rest is shared infrastructure, smaller but
denser because it implements the lifting, graph-checking, and solving
algorithms. Typed expressions and lifting use 6{,}283 lines; specifications,
1{,}872; driver and utilities, 4{,}447; and the event graph (2{,}402)
and graph checks (1{,}798) use vector blocks for reachability queries
and max-flow/min-cut to validate barrier prefixes across ISAs. All targets share
\sys's canonicalization solver (2{,}213 lines), which checks exact
equivalence by reducing expressions to canonical
forms~\cite{driscoll2026volta}, and a Lean backend
(2{,}487 Rust and 63 Lean lines)~\cite{moura2021lean}. The Lean backend translates candidate and
reference expressions into a \emph{challenge} of one equality or
absolute-error proposition per output element, with inputs quantified
over the reals and the user's tolerance $\varepsilon$ fixed in the
challenge. Acceptance requires proofs using only permitted axioms
(none equates an approximation with the exact function, which would
admit wrong kernels), an unchanged challenge, and \texttt{leanchecker} replay.

\para{ISA modeling limitations.}
Blackwell PTX's weak memory model~\cite{lustig2019ptx} combines
asynchronous transfers, Tensor Core execution, barrier phases, and
memory proxies. Beyond \S\ref{sec:limits}, our PTX model adds
transitivity and CLC assumptions and leaves \texttt{tcgen05.mma},
\texttt{tcgen05.cp}, and \texttt{tcgen05} fence ordering out of scope
(Appendix~\ref{app:ptx}). On Trainium, NKI.ISA hides native
synchronization~\cite{awsNkiInterface}, so we assume compiler-inserted
ordering (Appendix~\ref{app:trainium-assumptions}).

\para{AI assistance.}
The research ideas, checks and system design are ours. We used AI coding
assistants in implementation.

%% file: sections/evaluation.tex
\section{Evaluation}
\label{sec:evaluation}
Our evaluation answers four questions:
\begin{itemize}[leftmargin=2.1em]
  \item[\textbf{Q1}] Does one lifting and solving pipeline verify PTX,
    AMD, and Trainium library kernels and detect bugs?
    (\S\ref{sec:eval-libraries})
  \item[\textbf{Q2}] Can \sys verify approximate kernels under explicit
    error bounds, and how much do approximation transformations reduce
    the cost of Lean proofs? (\S\ref{sec:approximation-kernels})
  \item[\textbf{Q3}] Does type-aware lifting recover the numerical meaning
    of bit-level code? (\S\ref{sec:bit-tricks})
  \item[\textbf{Q4}] Does \sys handle kernel sizes used in production
    LLMs and other AI workloads?
    (\S\ref{sec:solving-speed})
\end{itemize}

\subsection{Experimental Setup}
\label{sec:methodology}

We target NVIDIA PTX, including Blackwell SM100~\cite{nvidiaPtxIsa};
AMD CDNA4 assembly for \texttt{gfx950} (Instinct MI355X)~\cite{amdCdna4Isa};
and AWS Trainium's NKI.ISA tensor-instruction interface~\cite{awsNkiInterface}.
We evaluate kernels from widely used libraries~\cite{costa2026aicompiler,cutlassRepository,deepGemmRepository,flashAttentionRepository,flashInferRepository,flashMlaRepository,tensorRtLlmRepository,thunderKittensRepository,tilelangRepository,tritonRepository,tritonGluonDocumentation,vllmRepository,aiterRepository,aklrRepository,clblastRepository,ckRepository,flyDslRepository,hipKittensRepository,miopenRepository,nki_samples,nki_library}
using their intended workloads and configurations. Each query pairs a kernel with its specification, launch configuration,
and input domain under the verdicts of \S\ref{sec:backends-overview},
where a \emph{finding} requires a concrete violation witness. We use
Claude Opus~5.5 to generate Lean proofs.
Unless otherwise stated, we run \sys using 16 CPU cores and
64~GB of RAM on a node with two 32-core AMD EPYC~9334 processors.

\begin{table}[t]
  \centering
  \footnotesize
  \setlength{\tabcolsep}{3pt}
  \begin{tabular*}{\columnwidth}{@{\extracolsep{\fill}}lrrrr@{}}
    \toprule
    Source & Tested & Accepted & Benign races & Findings \\
    \midrule
    \multicolumn{5}{@{}l}{\textbf{PTX libraries}} \\
    \addlinespace[2pt]
    AI as a Compiler & 77 & 75 & 1 & 2 \\
    CUTLASS & 28 & 26 & 20 & 2 \\
    DeepGEMM & 3 & 0 & 0 & 3 \\
    FlashAttention & 12 & 11 & 0 & 1 \\
    FlashInfer & 33 & 31 & 3 & 2 \\
    FlashMLA & 4 & 4 & 0 & 0 \\
    TensorRT-LLM & 138 & 123 & 0 & 15 \\
    ThunderKittens & 28 & 20 & 0 & 8 \\
    TileLang & 10 & 8 & 2 & 2 \\
    Triton (TritonBench) & 53 & 36 & 7 & 17 \\
    Triton Gluon & 24 & 19 & 1 & 5 \\
    vLLM & 180 & 170 & 0 & 10 \\
    \midrule
    Total & 590 & 523 & 34 & 67 \\
    \midrule
    \multicolumn{5}{@{}l}{\textbf{AMD HIP kernels}} \\
    \addlinespace[2pt]
    AITER & 20 & 16 & 0 & 4 \\
    AKLR & 14 & 11 & 0 & 3 \\
    CLBlast & 5 & 4 & 0 & 1 \\
    Composable Kernels & 30 & 17 & 0 & 13 \\
    FlyDSL & 28 & 22 & 0 & 6 \\
    HipKittens & 13 & 5 & 0 & 8 \\
    MIOpen & 22 & 19 & 0 & 3 \\
    Triton AMD & 5 & 5 & 0 & 0 \\
    \midrule
    Total & 137 & 99 & 0 & 38 \\
    \midrule
    \multicolumn{5}{@{}l}{\textbf{AWS Trainium (NKI.ISA model)}} \\
    \addlinespace[2pt]
    nki-samples & 22 & 22 & 0 & 0 \\
    nki-library & 20 & 18 & 0 & 4 \\
    \midrule
    Total & 42 & 40 & 0 & 4 \\
    \midrule
    \multicolumn{5}{@{}l}{\textbf{Fused}} \\
    \addlinespace[2pt]
    CUTLASS & 18 & 18 & 0 & 0 \\
    AMD & 18 & 18 & 0 & 2 \\
    OpenCL & 18 & 18 & 0 & 0 \\
    Triton & 18 & 18 & 0 & 0 \\
    \midrule
    Total & 72 & 72 & 0 & 2 \\
    \bottomrule
  \end{tabular*}
  \caption{Verification coverage for library and fused kernels.}
  \label{tab:library-evaluation}
\end{table}

\subsection{Verification of standard kernels}
\label{sec:eval-libraries}

\begin{table*}[t]
  \centering
  \small
  \setlength{\tabcolsep}{4pt}
  \renewcommand{\arraystretch}{1.05}
  \begin{tabular*}{\textwidth}{@{\extracolsep{\fill}}r l l l l@{}}
    \toprule
    ID & Target & Library / kernel & Bug and effect & Fix \\
    \midrule
    1 & PTX &
      vLLM fused-A GEMM &
      32 lanes re-initialize live mbarriers. &
      Initialize each mbarrier from lane 0. \\
    2 & PTX &
      TensorRT-LLM Kimi-K3 attnRes &
      Wrong TMEM lane quadrant: early dealloc. &
      Per-warp quadrant, wait before dealloc. \\
    3 & PTX &
      TensorRT-LLM MLA merge &
      In-place stats store races with loads. &
      Sync the token's lanes before the store. \\
    4 & PTX &
      CUTLASS SM100 cp.async\textsuperscript{6} &
      Missing async-proxy fence after cp.async. &
      Fence shared memory after consumer wait. \\
    5 & AMD &
      AITER fused QK RMSNorm &
      LDS race between rows' reductions. &
      Barrier before each later row's reduction. \\
    6 & AMD &
      FlyDSL gfx950 GEMM &
      Swizzle crosses rows: wrong outputs. &
      Size the LDS swizzle to $\mathit{block\_k}$. \\
    7 & AMD &
      HipKittens BF16 GEMM &
      LDS tile read before its load lands. &
      Read the tile after every wave's wait. \\
    8 & NKI.ISA &
      nki-library conv3d bwd &
      2D path yields incorrect gradients. &
      Use 3D when any depth exceeds one. \\
    9 & NKI.ISA &
      nki-library gdn\_cte\_bwd &
      Comment that dge\_mode.none drops ordering. &
      Correct the spec, no actual race. \\
    \bottomrule
  \end{tabular*}
  \caption{Case studies of approved and fixed issues.}
  \label{tab:bug-case-studies}
\end{table*}

\begin{table*}[t]
  \centering\scriptsize
  \setlength{\tabcolsep}{2pt}
  \begin{tabular*}{\textwidth}
    {@{\extracolsep{\fill}}lrrrrrrr|lrrrrrrr@{}}
    \toprule
    \multicolumn{8}{c|}{\textbf{Elementwise Triton activations}}
      & \multicolumn{8}{c}{\textbf{GEMMs fused with activations}} \\
    \cmidrule(lr){1-8}\cmidrule(lr){9-16}
    Kernel & $\varepsilon$ & With pass & \multicolumn{4}{c}{Lean duration (s)} & Speedup
      & Kernel & $\varepsilon$ & With pass & \multicolumn{4}{c}{Lean duration (s)} & Speedup \\
    \cmidrule(lr){4-7}\cmidrule(lr){12-15}
      & & (s) & Prep. & Write & Verify & Total &
      & & & (s) & Prep. & Write & Verify & Total & \\
    \midrule
    \texttt{tanh} & $9{\times}10^{-8}$ & 0.0019 & 37 & 826 & 133 (3) & 996 & $520{,}000\times$
      & CUTLASS GELU (tanh) & $8{\times}10^{-9}$ & 12.4 & 40 & 872 & 133 (3) & 1{,}045 & $84.4\times$ \\
    \texttt{softplus} & $2{\times}10^{-6}$ & 0.0022 & 37 & 554 & 253 (4) & 844 & $390{,}000\times$
      & AMD sigmoid & $4{\times}10^{-9}$ & 9.72 & 226 & 632 & 587 (2) & 1{,}444 & $149\times$ \\
    \texttt{gelu\_erf\_as} & $3{\times}10^{-7}$ & 0.0017 & 13 & 2{,}384 & 4{,}439 (18) & 6{,}836 & $4{,}000{,}000\times$
      & OpenCL SiLU & $8{\times}10^{-9}$ & 11.5 & 43 & 591 & 518 (1) & 1{,}152 & $99.9\times$ \\
    \texttt{gelu\_erf} & $1{\times}10^{-5}$ & 0.0027 & 148 & 2{,}934 & 741 (4) & 3{,}823 & $1{,}400{,}000\times$
      & Triton GELU (tanh) & $8{\times}10^{-9}$ & 21.2 & 265 & 655 & 294 (3) & 1{,}214 & $57.4\times$ \\
    \bottomrule
  \end{tabular*}
  \caption{Verification times (s); $\varepsilon$ is the tightest proven bound and parentheses count Lean verify calls.}
  \label{tab:triton-polynomial-proofs}
  \label{tab:approximation-times}
\end{table*}

We evaluate 841 kernels: 590 PTX kernels from 12 libraries, 137 AMD
kernels from eight, 42 Trainium kernels from two, and 72 fused
GEMMs (Table~\ref{tab:library-evaluation}).
We select common workloads from each library, covering matrix
multiplication, FlashAttention, softmax, RMSNorm, activation functions,
convolution, and pooling. We opened pull requests for reported bugs; maintainers across all
three ISAs accepted \nummergedprs{}.

\para{Error profiles and case studies.}
\phantomsection
\label{sec:library-case-studies}
We find bugs in \numbuggykernels{} of 841 tested kernels. Their types differ across
the three ISAs, and all 34 benign races are in PTX kernels.
Our PTX findings include synchronization, instruction-precondition,
and indexing defects. AMD's simpler ISA exposes fewer opportunities
for races.\footnote{For AMD Instinct MI355X;
future AMD architectures may differ.}
Arithmetic and indexing defects dominate its findings.
Table~\ref{tab:bug-case-studies} presents nine representative issues
across the three ISAs, all found using \sys.

\subsection{Lifting with Approximations}
\label{sec:approximation-kernels}
\label{sec:eval-elementwise-approximations}
\label{sec:lean-overhead}
\label{sec:eval-fused-activations}

For Q2, we evaluate \sys's ability to lift kernels with numerical
approximations on two manually constructed sets: four standalone
Triton activation kernels using polynomial approximations
(\S\ref{sec:sigmoid-challenge}), and GEMMs fused with 16 PyTorch
activations~\cite{pytorchActivations}: ReLU, LeakyReLU, Hardtanh,
Hardsigmoid, Hardswish, Softshrink, ELU, CELU, SELU, Sigmoid, SiLU,
Tanh, and two forms each of GELU~\cite{pytorchGelu} and
Softplus~\cite{pytorchSoftplus}. CUTLASS, AMD, OpenCL, and Triton each
implement 18 variants, 72 kernels in total
(Table~\ref{tab:library-evaluation}, Fused).
Ten activations branch on input values, which Volta cannot execute as
it requires static branch conditions~\cite{driscoll2026volta}; the
rest compile to numerical approximations.
\sys verifies both sets: Lean bounds the error of the four standalone
activations (Table~\ref{tab:triton-polynomial-proofs}, left) and,
after fixes, \sys verifies all 72 fused GEMMs against $C=\phi(AB)$.
We compare direct Lean proofs with verification through a shared
transformation pass of reusable rewrites.

Direct Lean verification is slow: an LLM agent must write a
proof for each obligation and Lean must check
it~\cite{qiang2026tensorlean,hou2026txverify}. The transformation pass
speeds up verification of the four standalone activations by
$390{,}000$-$4{,}000{,}000\times$
(Table~\ref{tab:approximation-times}, left). On the four fused GEMM
examples (right), it cuts verification time from 1{,}045-1{,}444\,s to
9.72--21.2\,s, a $57.4$--$149\times$ speedup; each kernel
produces a $64\times256$ output tile, and even
checking cached Lean proofs takes 95--133\,s. Phase~3's
reusable rewrites (\S\ref{sec:lifting-overview}) let
canonicalization resolve each occurrence without a new Lean proof,
enabling feedback inside kernel-generation or LLM training loops.

Verification exposed two AMD kernel bugs, both reported and fixed.
In CK Tile's \texttt{FastGeluAsm}, inline assembly overwrote a
register still needed by the surrounding computation; the other arose
when linking a function used by a fused kernel.

\subsection{Bitwise Functions}
\label{sec:bit-tricks}

For Q3, we test type-aware lifting (\S\ref{sec:lifting-overview})
on two production binary GEMMs from CUTLASS and AMD, and three
BitDelta versions~\cite{liu2024bitdelta}.
The binary GEMMs implement signed binary dot products with XNOR and
population count~\cite{hubara2016bnn}. BitDelta decodes packed bits into
$\pm1$ matrix operands; we evaluate Triton-generated PTX and AMD CDNA4
assembly, plus PTX from \emph{AI as a
Compiler}~\cite{costa2026aicompiler}. No existing framework verifies
these five kernels against their arithmetic specifications.

\subsection{Matrix multiplication scaling}
\label{sec:solving-speed}
For Q4, we scale matrix multiplication along the reduction dimension, as
it uses the most verifier memory of our evaluated kernels.

\begin{figure}[t]
  \centering
  \includegraphics[width=\columnwidth]{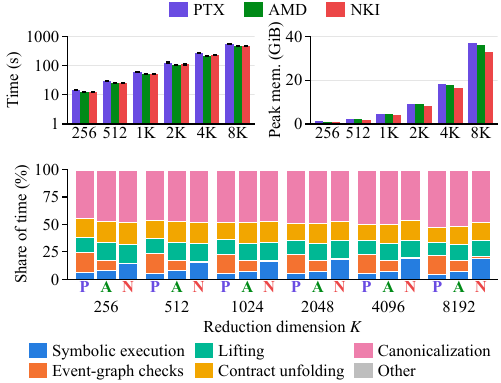}
  \caption[Matrix multiplication scaling experiment.]{Matrix multiplication scaling experiment.}
  \label{fig:matmul-solving-speed}
\end{figure}

Figure~\ref{fig:matmul-solving-speed} reports verification time and
peak memory for one $256\times64$ output block (16,384 outputs) of
multiplying two square $K\times K$ matrices ($K=256$-$8192$, reading
$256\times K$ and $K\times64$ slices) across the three ISAs.
The three ISAs show similar timing trends, rising from 12-14 seconds
at $K=256$ to 453-558 seconds at $K=8192$.
Peak memory increases from 1.21\,GiB to 36.94\,GiB on PTX,
1.15\,GiB to 35.94\,GiB on AMD, and 1.05\,GiB to 32.88\,GiB on
NKI.ISA. This demonstrates that \sys scales to realistic workloads.

%% file: sections/related-work.tex
\section{Related Work}
\label{sec:related-work}
\stepcounter{footnote}%
\footnotetext{Independent discovery.}%
\para{Kernel generation and optimization.}
Compilers separate algorithms from schedules~\cite{ragankelley2013halide}
and optimize tensor programs through autotuning~\cite{chen2018tvm,tillet2019triton,zheng2020ansor},
hardware tensor primitives~\cite{feng2023tensorir}, composable search~\cite{shao2022metaschedule}, and warp-specialized software pipelining~\cite{soi2026twill}.
Search over loop-free binaries validates candidates~\cite{schkufza2013stoke}; tensor-program
search checks equivalence probabilistically~\cite{wu2025mirage}.
KPerfIR~\cite{guan2025kperfir} shares a compiler IR for GPU performance analysis, whereas \sys uses a shared representation for correctness across ISAs.

\para{LMs for kernels.}
Models learn tensor-program schedules~\cite{zhai2024tlm}; benchmarks measure
speed and sampled correctness~\cite{ouyang2025kernelbench}. Generators use
reinforcement learning~\cite{baronio2026kevin,dai2026cudaagent,liu2026drkernel},
refine CuTe kernels~\cite{saba2026cutegen}, target AMD Triton~\cite{wang2025geak}, or check data-flow invariants during agentic optimization~\cite{mai2026ave}.
\sys pairs models with symbolic synthesis~\cite{dong2025qimeng} to translate across ISAs, and adds reusable validation semantics.

\para{Kernel equivalence.}
Tools check kernel equivalence~\cite{driscoll2026volta,costa2026aicompiler},
including real arithmetic with reduced concurrency~\cite{wu2026sentryward,gargary2026resolve},
detect PTX bugs~\cite{vu2026racer}, and bound floating-point error~\cite{lee2018math}.
Other approaches use dependent types and separation logic~\cite{martinez2026kuiper}
or check barriers~\cite{sharma2015weft}.
At the training-system level, TrainVerify~\cite{lu2025trainverify} verifies distributed training plans and OpGuard~\cite{zhou2026opguard} compares production executions dynamically. \sys instead verifies compiled kernels at the accelerator interface.
\sys shares type-aware lifting across ISAs and solvers.

\para{Concurrency.}
Static~\cite{li2010pug,li2012gklee,betts2012gpuverify,leung2012amplification,cogumbreiro2021faial}
and dynamic~\cite{eizenberg2017barracuda,peng2018curd,kamath2021iguard,nvidiaSanitizer}
tools detect races; barrier analyses address synchronization~\cite{sharma2015weft}
and deadlocks~\cite{cogumbreiro2015armus}. For CPUs, prior work
separates instruction semantics from concurrency: Sail
specifies sequential ISA behavior~\cite{armstrong2019sail},
while operational~\cite{flur2016armv8} and
axiomatic~\cite{alglave2014herding} models define allowed concurrent
executions. This work does not address
functional equivalence. Weak-memory models for
GPUs~\cite{alglave2015gpu,lustig2019ptx} motivate \sys's explicit
ordering and visibility checks, combined with functional proofs.

\para{Validation and rewriting.}
Translation validation checks individual compilations~\cite{pnueli1998validation,necula2000validation},
including bounded LLVM validation~\cite{lopes2021alive2}.
Equality saturation~\cite{tate2009equality,willsey2021egg,yang2021tensat}
and verified rewrites~\cite{newcomb2020halide,liu2022atl} reason about expressions.
Identity testing for exponentiation circuits~\cite{li2026identity}
establishes guarantees for randomized finite-field checks used in Mirage.
\sys supplies lifted expressions retaining
types and bit representations.

%% file: sections/conclusion.tex
\section{Conclusion}
\label{sec:conclusion}

LLMs generate kernels faster than anyone can validate them, and
existing verifiers fail where the speedups are: bit-level encodings,
numerical approximations, and asynchronous execution. \sys narrows
this gap by running LLVM's architecture in reverse. Frontends for PTX,
AMD assembly, and NKI.ISA turn kernels into typed expressions and an
event graph. Graph checks show that each kernel computes one
expression in every schedule; shared lifting recovers its meaning
despite approximations. A new ISA adds only a frontend. On 841
kernels, \sys finds bugs in \numbuggykernels{} and verifies bit-level and approximate
kernels that prior verifiers reject.

%% file: sections/acknowledgments.tex
\section*{Acknowledgments}
We thank Awad Muhammad and Osama Muhammad from AMD for their support and
helpful discussions about AMD architectures. We also thank Mengdi Wu for
insightful discussions.

%% file: sections/appendix-proofs.tex
\section{Formal Model and Proofs}\label{app:shared}\label{app:proofs}\label{sec:model}\label{sec:race-checking}\label{sec:abstract-machine}

This appendix formalizes the event graph model and proves the graph-check, symbolic-evaluation, lifting, and end-to-end verification guarantees of Sections~\ref{sec:overview}--\ref{sec:planned-expression-lifting}.

\subsection{Event Graph and Execution Semantics}\label{app:model}\label{sec:model-structure}\label{sec:model-sem}\label{sec:model-targets}\label{app:target-model}\label{app:lowering}\label{app:graph}

Under a fixed launch configuration, a \emph{statically unfolded} kernel has memory accesses, resource operations, and synchronization independent of input and schedule-dependent values, with schedule-dependent values entering only through memory reads, as discussed in Section~\ref{sec:limits}. Even a racy execution therefore unfolds to the same events, causal edges, and barrier operations; well-synchronization (Definition~\ref{def:gen}) then ensures every schedule induces the same barrier synchronization edges. Select instructions may still produce conditional arithmetic expressions without altering the event graph. We track memory locations $\Loc$, with kernel inputs and outputs $\Loc_{\mathrm{in}}, \Loc_{\mathrm{out}} \subseteq \Loc$, each holding a value in $\Val$.

\begin{definition}\label{def:events}\label{def:barrier}\label{def:structure}
An \emph{event graph} is a tuple $P = (E, {\dep}, B, \mathcal{C})$ consisting of four components.
\begin{itemize}[nosep,leftmargin=*]
\item A finite set of \emph{events} $E$. Each $e \in E$ has ordered read and distinct-write footprints $R(e), W(e) \subseteq \Loc$, a transfer function $f_e : \Val^{|R(e)|} \to \Val^{|W(e)|}$, and a legality guard $g_e \subseteq \Val^{|R(e)|}$.
\item A DAG of \emph{causal edges} ${\dep} \subseteq E \times E$ recording orders guaranteed in every execution, such as program order, asynchronous issue--effect--completion, and hardware FIFO order.
\item A finite set of \emph{counting barriers} $B$. Each $b \in B$ has a valid counter set $V_b \subseteq \Z^d \setminus \{\vec{0}\}$, an initial counter $n_b \in V_b$, update events $U_b \subseteq E$ with step vectors $\ell(u) \in \Z^d$, and wait events $Q_b \subseteq E$. Each wait $w \in Q_b$ has a target-generation map $t_w : \N \to \N \cup \{-1\}$ satisfying $t_w(p) \le p$ and a paired wait-return $\ret(w) \in E$ with $w \dep \ret(w)$.
\item A finite set of frontend-declared \emph{custom checks} $\mathcal{C}$, which are predicates over $(E, {\ltExec})$ instantiated by the \textsc{Ordered}, \textsc{Before}, \textsc{Between}, and \textsc{Through} checks of Section~\ref{sec:planned-custom-checks}.
\end{itemize}
\end{definition}

A wait that starts in generation $p$ waits for generation $t_w(p)$ to complete, where $-1$ means it does not wait. Barrier updates, waits, and fences carry empty location footprints $R(e) = W(e) = \emptyset$, and each event performs at most one update or wait on one barrier, so all $U_b$ and $Q_b$ are pairwise disjoint across $b \in B$.

A state of $P$ is either the error state $\mathit{err}$ or a tuple $\sigma = (D, \beta, \theta)$ consisting of executed events $D \subseteq E$, barrier states $\beta(b) = (p_b, m_b) \in \N \times V_b$ for each $b \in B$, and recorded wait targets $\theta : D \cap \bigcup_{b \in B} Q_b \to \N \cup \{-1\}$. At $\sigma = (D, \beta, \theta)$, an unexecuted event $e \in E \setminus D$ is \emph{enabled}, written $\mathsf{en}(\sigma, e)$, if every $e' \dep e$ lies in $D$ and, whenever $e = \ret(w)$ for $w \in Q_b$, $p_b > \theta(w)$.

\begin{definition}\label{def:exec-sem}
Starting from $\sigma_0 = (\emptyset, \beta_0, \emptyset)$ with $\beta_0(b) = (0, n_b)$ for each $b \in B$, the \emph{execution semantics} of $P$ steps enabled events from $\sigma = (D, \beta, \theta)$ (with $\beta(b) = (p_b, m_b)$) by the transition relation $\sigma \xrightarrow{e} \sigma'$ below, writing $m' = m_b + \ell(u)$ for updates. An \emph{execution} of $P$ is a finite sequence $\sigma_0 \xrightarrow{e_1} \cdots \xrightarrow{e_k} \sigma_k$.
\begin{center}
\footnotesize
\setlength{\tabcolsep}{3.5pt}
\begin{tabular}{@{}lll@{}}
\toprule
Rule & Enabled event and guard & Next state $\sigma'$ \\
\midrule
\textsc{Event} & $e \notin \bigcup_{b \in B}(U_b \cup Q_b)$ & $(D \cup \{e\}, \beta, \theta)$ \\
\textsc{Wait} & $w \in Q_b$ & $(D \cup \{w\}, \beta, \theta[w \mapsto t_w(p_b)])$ \\
\textsc{Update} & $u \in U_b$, $m' \in V_b$ & $(D \cup \{u\}, \beta[b \mapsto (p_b, m')], \theta)$ \\
\textsc{Reset} & $u \in U_b$, $m' = \vec{0}$ & $(D \cup \{u\}, \beta[b \mapsto (p_b + 1, n_b)], \theta)$ \\
\textsc{Err} & $u \in U_b$, $m' \notin V_b \cup \{\vec{0}\}$ & $\mathit{err}$ \\
\bottomrule
\end{tabular}
\end{center}
\end{definition}

\begin{definition}\label{def:run}\label{def:trace-gen}
A \emph{schedule} $\tau$ of $P$ is the event sequence $e_1, \dots, e_k$ of a maximal execution $\sigma_0 \xrightarrow{e_1} \cdots \xrightarrow{e_k} \sigma_k$, with status $\mathit{err}$ if $\sigma_k = \mathit{err}$, $\mathit{deadlock}$ if $\sigma_k \neq \mathit{err}$ and $D_k \subsetneq E$, and \textsc{Done} otherwise. Its \emph{generation map} $\mathrm{Gen}(\tau)$ assigns each update $e_i \in U_b$ the generation $p_b$ in $\sigma_{i-1}$ and each wait $w \in Q_b$ the target $\theta(w)$ recorded when $w$ steps. We say $b$ \emph{completes} generation $k$ if an update of $U_b$ steps by \textsc{Reset} from a state with $p_b = k$.
\end{definition}

Evaluating a schedule $\tau = (e_1, \dots, e_k)$ on input $x$ yields stores $\mu_0, \dots, \mu_k : \Loc \to \Val$. The initial store $\mu_0$ holds $x$ on $\Loc_{\mathrm{in}}$ and $\bot$ elsewhere, and each $\mu_i$ equals $\mu_{i-1}$ except on $W(e_i)$, where it holds $f_{e_i}(\mu_{i-1}(R(e_i)))$. A guard is violated at $e_i$ if its operands $\mu_{i-1}(R(e_i))$ lie outside $g_{e_i}$, and $\Out(\tau, x)$ is $\mu_k$ restricted to $\Loc_{\mathrm{out}}$ when $\tau$ reaches \textsc{Done}. Throughout this appendix, we write $p_b(\sigma)$ for barrier $b$'s generation in $\sigma \neq \mathit{err}$. Because all $U_b$ and $Q_b$ are disjoint and \textsc{Update}, \textsc{Reset}, and \textsc{Err} partition the values of $m_b + \ell(u)$, exactly one rule applies to any enabled event, so an execution's event sequence determines its states. Moreover, since each step executes a fresh event from finite $E$, every execution extends to a maximal schedule.

\subsection{Execution Order and Schedules}\label{app:order}\label{sec:model-backend}\label{sec:model-abstract}

We now formalize well-synchronization, execution order, race freedom, and the correspondence between schedules and linear extensions.

\begin{definition}\label{def:gen}\label{def:stable}
Event graph $P$ is \emph{well-synchronized} if every schedule of $P$ reaches \textsc{Done} and any two schedules $\tau$ and $\tau'$ share the same generation map, $\mathrm{Gen}(\tau) = \mathrm{Gen}(\tau')$. We write $\globalGenMap$ for this common map and $U_b^k = \{u \in U_b \mid \globalGenMap(u) = k\}$ for each $k \in \N$, taking $U_b^{-1} = \emptyset$.
\end{definition}

\begin{definition}\label{def:order}\label{def:hb}\label{def:conflict}\label{def:drf}
For a well-synchronized $P$, the barrier synchronization edges are $B_{\execsub} = \{(u, \ret(w)) \mid b \in B, w \in Q_b, u \in U_b^{\globalGenMap(w)}\}$, and the \emph{execution order} is the transitive closure ${\ltExec} = ({\dep} \cup B_{\execsub})^+$. Two distinct events $a, b \in E$ \emph{conflict} on $\ell \in \Loc$ if $\ell \in (R(a) \cup W(a)) \cap (R(b) \cup W(b))$ and $\ell \in W(a) \cup W(b)$. Graph $P$ is \emph{race-free} if every conflicting pair $a, b \in E$ satisfies $a \ltExec b$ or $b \ltExec a$, and \emph{passes the graph checks} if it is well-synchronized, race-free, and satisfies every custom check in $\mathcal{C}$ on $(E, {\ltExec})$.
\end{definition}

\para{DRF-style weak-memory model.}
Rather than modeling racy weak-memory executions, \sys takes a data-race-free (DRF) approach~\cite{adve1990weak,batty2016overhauling,lustig2019ptx}, checking race freedom and visibility on the execution order ${\ltExec}$ so accepted kernels reduce to schedules of $P$. Linking ${\ltExec}$ to a target's weak memory model assumes only that its lowered causal edges ${\dep}$ and matched barrier edges $B_{\execsub}$ compose transitively into target happens-before once target visibility rules hold. Unlike sequential consistency, ordering two events in ${\ltExec}$ alone does not guarantee target-specific memory visibility or hardware resource liveness. Each frontend therefore declares its target's extra visibility and lifetime obligations as custom checks in $\mathcal{C}$. Appendices~\ref{app:ptx}--\ref{app:trainium-assumptions} state the lowering and transitivity assumptions that connect each target's weak memory model to $P$. Under those assumptions, passing all three graph checks ensures that every modeled hardware execution follows a schedule of $P$~\cite{adve1990weak,batty2016overhauling,lustig2019ptx}. In every such schedule, each read observes the latest prior write and no target visibility or lifetime rule is violated. Finally, checking lifetimes on ${\ltExec}$ after well-synchronization is non-circular. Because every execution of a well-synchronized graph extends to a linear extension of ${\ltExec}$ by Proposition~\ref{prop:linear-ext}, every executed prefix is downward-closed under ${\ltExec}$, so no execution can step a use before its setup or after its teardown.

In a well-synchronized graph, a barrier has moved past generation $k$ precisely when generation $k$ completes and all of its updates have executed.

\begin{lemma}\label{lem:gen-complete}
Let $P$ be well-synchronized. For any execution ending in $\sigma = (D, \beta, \theta)$ and any generation $k \in \N$, barrier $b$ has passed generation $k$, meaning $p_b(\sigma) > k$, if and only if $b$ completes generation $k$ (equivalently, in some or every schedule) and $U_b^k \subseteq D$.
\end{lemma}
\begin{proof}
Extend the execution to a schedule $\tau'$, which reaches \textsc{Done} with $\mathrm{Gen}(\tau') = \globalGenMap$. If $p_b(\sigma) > k$, then some step before $\sigma$ exited generation $k$ via \textsc{Reset}, so $b$ completes $k$ in $\tau'$. Because $p_b$ never decreases, no event after $\sigma$ steps at generation $k$, giving $U_b^k \subseteq D$. Conversely, if $b$ completes $k$ in some schedule $\tau$, then $U_b^k$ is non-empty and its updates satisfy $n_b + \sum_{u \in U_b^k} \ell(u) = \vec{0}$. Since $\tau'$ reaches \textsc{Done} with $\mathrm{Gen}(\tau') = \globalGenMap$, every update of $U_b^k$ executes at generation $k$ in $\tau'$, so all earlier updates of $U_b^k$ step via \textsc{Update} and the last sums to $\vec{0}$ and steps via \textsc{Reset} to $k + 1$. Thus $b$ completes $k$ in every schedule, and when $U_b^k \subseteq D$, this reset occurs before $\sigma$, giving $p_b(\sigma) > k$.
\end{proof}

A \emph{linear extension} of $(E, {\ltExec})$ is a sequence listing every event of $E$ once such that $a$ appears before $b$ whenever $a \ltExec b$. Because Lemma~\ref{lem:gen-complete} fixes when each barrier advances, the schedules of $P$ are exactly the linear extensions of $(E, {\ltExec})$.

\begin{proposition}\label{prop:order}\label{prop:linear-ext}\label{thm:linear}
If $P$ is well-synchronized, then ${\ltExec}$ is a strict partial order on $E$, and an event sequence is a schedule of $P$ if and only if it is a linear extension of $(E, {\ltExec})$.
\end{proposition}
\begin{proof}
\emph{Schedules are linear extensions.} Any schedule $\tau$ reaches \textsc{Done} and lists every event of $E$ once. Causal edges $a \dep b$ hold in $\tau$ by enabling. For a barrier edge $(u, \ret(w)) \in B_{\execsub}$ with $u \in U_b^k$ and $\globalGenMap(w) = k$, enabling $\ret(w)$ requires $p_b > k$, which by Lemma~\ref{lem:gen-complete} forces all of $U_b^k$, and in particular $u$, to execute before $\ret(w)$. By transitivity, $\tau$ is a linear extension of $(E, {\ltExec})$. Since extending the empty execution yields a schedule in which no event precedes itself, ${\ltExec}$ is irreflexive and hence a strict partial order.

\emph{Linear extensions are schedules.} Let $e_1, \dots, e_n$ be a linear extension of $(E, {\ltExec})$. We show by induction on $i$ that $e_1, \dots, e_i$ is an execution ending in $\sigma_i = (D_i, \beta_i, \theta_i) \neq \mathit{err}$ with $D_i = \{e_1, \dots, e_i\}$. The base case $i = 0$ is the empty execution. For $i \to i + 1$, event $e_{i+1}$ lies outside $D_i$, and every $e' \dep e_{i+1}$ lies in $D_i$ because $e' \ltExec e_{i+1}$. If $e_{i+1} = \ret(w)$ for $w \in Q_b$, then $w \dep \ret(w)$ places $w \in D_i$, and extending the prefix to a schedule $\tau^*$ fixes $\theta_i(w) = \globalGenMap(w) = k$. If $k = -1$, then $p_b(\sigma_i) \ge 0 > k$ immediately. If $k \ge 0$, then $\ret(w)$ steps in $\tau^*$ from $p_b > k$, so $b$ completes $k$ by Lemma~\ref{lem:gen-complete}. Every $u \in U_b^k$ satisfies $(u, \ret(w)) \in B_{\execsub}$ and hence $u \ltExec e_{i+1}$, so $U_b^k \subseteq D_i$, giving $p_b(\sigma_i) > k$ by Lemma~\ref{lem:gen-complete}. Thus $e_{i+1}$ is enabled. Its step cannot reach $\mathit{err}$ without creating a faulting schedule, and at $i = n$ we have $D_n = E$, so the execution is maximal.
\end{proof}

\subsection{Characterization of Well-Synchronization}\label{app:sync}\label{sec:guar-sync}\label{sec:guar-vis}

Algorithm~\ref{alg:certify} certifies well-synchronization from a single simulated schedule $\tau$. It builds the candidate execution order ${\ltExec^\tau} = ({\dep} \cup B_{\execsub}^\tau)^+$ from $\mathrm{Gen}(\tau)$ and checks cross-generation order, wait stability, and prefix validity for each barrier.

\begin{algbox}{Single-schedule well-synchronization check $\textsc{WellSync}(P)$.}{alg:certify}
\textbf{Inputs:} Event graph $P = (E, \dep, B, \mathcal{C})$ with barriers $b = (n_b, V_b, U_b, Q_b) \in B$.\\[2pt]
1: Simulate one schedule $\tau$ of $P$\\
2: \textbf{if} $\tau$ does not reach \textsc{Done} \textbf{then return} $\mathsf{false}$\\
3: ${\ltExec^\tau} \leftarrow ({\dep} \cup B_{\execsub}^\tau)^+$\\
4: \textbf{for each} barrier $b \in B$ with generation-$k$ updates $U_b^k$ in $\tau$ \textbf{do}\\
5: \hspace*{1em}\textbf{check} $\forall k < k', u \in U_b^k, u' \in U_b^{k'}, u \ltExec^\tau u'$\\
6: \hspace*{1em}\textbf{check} $\forall w \in Q_b$ and $p$ active at $w$ under $\ltExec^\tau$,\\
\hspace*{2.2em}$t_w(p) = \mathrm{Gen}(\tau)(w)$\\
7: \hspace*{1em}\textbf{check} $\forall k$ and incomplete $\ltExec^\tau$-downward-closed $\emptyset \subsetneq S \subseteq U_b^k$,\\
\hspace*{2.2em}$n_b + \sum_{u \in S} \ell(u) \in V_b$\\
8: \textbf{return} $\mathsf{true}$ \textbf{if} all checks pass \textbf{else} $\mathsf{false}$
\end{algbox}

\begin{definition}\label{def:active}\label{def:incomplete}
Let $\tau$ reach \textsc{Done} with candidate order ${\ltExec^\tau}$ and generation-$k$ updates $U_b^k = \{u \in U_b \mid \mathrm{Gen}(\tau)(u) = k\}$.
\begin{itemize}[nosep,leftmargin=*]
\item A generation $p$ that $b$ visits in $\tau$ is \emph{active at $w \in Q_b$} under ${\ltExec^\tau}$ when it is both \emph{reachable} and \emph{open} at $w$. Reachable means no earlier update $u \in U_b^k$ with $k < p$ satisfies $w \ltExec^\tau u$, and open means that whenever $b$ completes $p$ in $\tau$, some $u \in U_b^p$ satisfies $u \not\ltExec^\tau w$.
\item A \emph{prefix} of $U_b^k$ under ${\ltExec^\tau}$ is a non-empty subset $S \subseteq U_b^k$ closed under ${\ltExec^\tau}$-predecessors in $U_b^k$. It is \emph{incomplete} if $S \subsetneq U_b^k$ or $b$ does not complete generation $k$ in $\tau$.
\end{itemize}
\end{definition}

An execution \emph{agrees with} $\tau$ if every update $u \in U_b$ in it steps at $p_b = \mathrm{Gen}(\tau)(u)$ and every wait $w \in Q_b$ records $\theta(w) = \mathrm{Gen}(\tau)(w)$. Whenever an agreeing execution ends in $\sigma = (D, \beta, \theta)$ with $\beta(b) = (p_b, m_b)$, generation $p_b$ starts at $n_b$ and steps exactly $D \cap U_b^{p_b}$ via \textsc{Update}, so $m_b = n_b + \sum_{u \in D \cap U_b^{p_b}} \ell(u)$. In any agreeing schedule reaching \textsc{Done}, $b$ completes generation $k$ via \textsc{Reset} on the last update of $U_b^k$ if and only if $n_b + \sum_{u \in U_b^k} \ell(u) = \vec{0}$.

\begin{lemma}\label{prop:checks}
If $\textsc{WellSync}(P)$ returns $\mathsf{true}$ with simulated schedule $\tau$, then $P$ is well-synchronized and every schedule agrees with $\tau$.
\end{lemma}
\begin{proof}
We first prove by induction on execution length that every execution agrees with $\tau$ and ends in $\sigma = (D, \beta, \theta) \neq \mathit{err}$ preserving two properties. \emph{Downward closure} requires that no event steps before its ordered predecessors, so $D$ is downward-closed under ${\ltExec^\tau}$. \emph{Generation completion} mirrors Lemma~\ref{lem:gen-complete}, requiring for every $k \in \N$ that $p_b(\sigma) > k$ holds if and only if $b$ completes generation $k$ in $\tau$ and $U_b^k \subseteq D$.

The base case $\sigma_0$ holds because $D = \emptyset$, $p_b = 0$, and every completed generation has non-empty $U_b^k$. For the inductive step, let $e$ be enabled at $\sigma = (D, \beta, \theta)$. We first verify downward closure of $D \cup \{e\}$. Every $e' \dep e$ lies in $D$ by enabling, and any $(u, e) \in B_{\execsub}^\tau$ has $e = \ret(w)$ with $u \in U_b^{\theta(w)}$ and $p_b(\sigma) > \theta(w)$, so $u \in D$ by generation completion. If $e \notin \bigcup_{b \in B}(U_b \cup Q_b)$, rule \textsc{Event} leaves $\beta$ and $\theta$ unchanged, preserving agreement and generation completion. Otherwise, let $e \in U_b \cup Q_b$ with $\beta(b) = (p_b, m_b)$.
\begin{itemize}[nosep,leftmargin=*]
\item \emph{Wait $e = w \in Q_b$.} Rule \textsc{Wait} preserves $\beta$, hence generation completion and non-faulting. For agreement, wait stability gives $t_w(p_b) = \mathrm{Gen}(\tau)(w)$ once $p_b$ is active at $w$ under ${\ltExec^\tau}$. By generation completion, every $k < p_b$ completes in $\tau$, so $b$ visits $p_b$ in $\tau$ and $U_b^k \subseteq D$. Because $w \notin D$ and $D$ is downward-closed, no $u \in U_b^k$ satisfies $w \ltExec^\tau u$, so $p_b$ is reachable at $w$. Whenever $b$ completes $p_b$ in $\tau$, generation completion at $p_b \not> p_b$ yields $U_b^{p_b} \not\subseteq D$. Picking any $u \in U_b^{p_b} \setminus D$, downward closure of $D \cup \{w\}$ implies $u \not\ltExec^\tau w$, leaving $p_b$ open at $w$.
\item \emph{Update $e = u \in U_b^k$.} Because $u \notin D$, generation completion gives $k \ge p_b$. If $k > p_b$, then $b$ completes $p_b$ in $\tau$ and cross-generation order places all of $U_b^{p_b}$ before $u$. Downward closure of $D \cup \{u\}$ would then force $U_b^{p_b} \subseteq D$, contradicting generation completion at $p_b$. Thus $k = p_b = \mathrm{Gen}(\tau)(u)$. By downward closure of $D \cup \{u\}$, $S = (D \cap U_b^{p_b}) \cup \{u\}$ is a prefix of $U_b^{p_b}$ with new counter $m' = n_b + \sum_{u' \in S} \ell(u')$. If $S$ is incomplete, prefix validity gives $m' \in V_b$, so $u$ steps via \textsc{Update} and preserves generation completion because $S$ remains incomplete at $p_b$. Otherwise $S = U_b^{p_b}$ and $b$ completes $p_b$ in $\tau$, so $m' = \vec{0}$ and $u$ steps via \textsc{Reset} to $p_b + 1$. This preserves generation completion at $p_b$ since $U_b^{p_b} \subseteq D \cup \{u\}$, and leaves every $j > p_b$ unchanged since $u \notin U_b^j$.
\end{itemize}

Finally, no incomplete execution can deadlock. For any execution ending in $\sigma = (D, \beta, \theta)$ with $D \subsetneq E$, let $e$ be the first event of $\tau$ outside $D$. Every causal predecessor of $e$ precedes $e$ in $\tau$ and lies in $D$. If $e = \ret(w)$ for $w \in Q_b$, then $w \dep e$ places $w \in D$ with $\theta(w) = \mathrm{Gen}(\tau)(w) = k$; if $k = -1$ then $p_b(\sigma) \ge 0 > k$ immediately, and if $k \ge 0$ then in $\tau$ generation $k$ completes and all of $U_b^k$ steps before $e$, so $U_b^k \subseteq D$ and generation completion gives $p_b(\sigma) > k = \theta(w)$. Thus $e$ is enabled, so every schedule reaches \textsc{Done} and agrees with $\tau$.
\end{proof}

\restate{barriertheorem}{thm:stable}

\begin{proof}
Lemma~\ref{prop:checks} proves the reverse direction. For the forward direction, suppose $P$ is well-synchronized, so $\tau$ reaches \textsc{Done}, every schedule agrees with $\tau$, and ${\ltExec^\tau} = {\ltExec}$. We verify all three properties checked by Algorithm~\ref{alg:certify} using Lemma~\ref{lem:gen-complete} and Proposition~\ref{prop:linear-ext}.
\begin{itemize}[nosep,leftmargin=*]
\item \emph{Cross-generation order.} Take $k < k'$, $u \in U_b^k$, and $u' \in U_b^{k'}$. If $u \not\ltExec u'$, the strict partial order $(E, {\ltExec})$ has a linear extension placing $u'$ before $u$, which is a schedule by Proposition~\ref{prop:linear-ext} and contradicts that $p_b$ never decreases. Thus $u \ltExec u'$.
\item \emph{Wait stability.} Let $p$ be active at $w \in Q_b$, and let $D$ be the ${\ltExec}$-downward closure of $\{e \mid e \ltExec w\} \cup \bigcup_{k < p} U_b^k$. Because $p$ is reachable at $w$, no update in $\bigcup_{k < p} U_b^k$ follows $w$, so $w \notin D$ and Proposition~\ref{prop:linear-ext} yields a schedule executing $D$ followed immediately by $w$. Every $k < p$ completes in $\tau$ with $U_b^k \subseteq D$. By cross-generation order, any $u \in D \cap U_b^p$ satisfies $u \ltExec w$, and because $p$ is open at $w$, we have $U_b^p \not\subseteq D$ whenever $b$ completes $p$. Lemma~\ref{lem:gen-complete} therefore places $b$ in generation $p$ when $w$ steps, giving $t_w(p) = \mathrm{Gen}(\tau)(w)$ by agreement.
\item \emph{Prefix validity.} Let $S$ be an incomplete prefix of $U_b^k$, and let $D$ be the ${\ltExec}$-downward closure of $S$. Then $D \cap U_b^k = S$, and every $j < k$ completes in $\tau$ with $U_b^j \subseteq D$ by cross-generation order. Executing $D$ first via Proposition~\ref{prop:linear-ext} places $b$ in generation $k$ by Lemma~\ref{lem:gen-complete}, because $S$ is incomplete, with valid counter $n_b + \sum_{u \in S} \ell(u) \in V_b$.
\end{itemize}
\end{proof}

\subsection{Efficient Barrier Counter Checking}\label{app:cut}

Theorem~\ref{thm:stable} proves Algorithm~\ref{alg:certify} correct. Cross-generation order and wait stability reduce to graph reachability, whereas prefix validity must test all incomplete prefixes without enumerating them. For a scalar countdown barrier with $V_b = \{1, \dots, n_b\}$ and step $-1$, every incomplete prefix has fewer than $n_b$ updates and stays positive automatically.

For a split arrival-and-transaction barrier (\S\ref{sec:planned-custom-checks}), each generation starts at $n_b = (r_0, 0)$ with $r_0 \ge 1$, update steps $\ell(u) = (\Delta r(u), \Delta t(u))$, and valid non-reset states $V_b = \{(r, t) \in \Z^2 \mid r > 0 \text{ or } (r = 0 \text{ and } t > 0)\}$. Let $\textsc{MaxClosure}(X, \omega)$ denote the maximum of $\sum_{u \in S} \omega(u)$ over all ${\ltExec^\tau}$-downward-closed subsets $S \subseteq X$, including $\emptyset$, computed by one minimum $s$--$t$ cut~\cite{hochbaum2001closure}. Algorithm~\ref{alg:cut} encodes $V_b$ with a single scalar weight and excludes the full set $U_b^k$ in completed generations by omitting each maximal update in turn.

\begin{algbox}{Minimum-cut check of the incomplete prefixes of $U_b^k$.}{alg:cut}
\textbf{Inputs:} Generation-$k$ updates $U_b^k$ of barrier $b$ in $\tau$, with $n_b = (r_0, 0)$.\\[2pt]
1: $\lambda \leftarrow 1 + \max\left(\sum_{\Delta t(u) > 0} \Delta t(u), \sum_{\Delta t(u) < 0} |\Delta t(u)|\right)$\\
2: $w(u) \leftarrow \lambda \Delta r(u) + \Delta t(u)$ for each $u \in U_b^k$\\
3: $\mathcal{X} \leftarrow \{U_b^k \setminus \{z\} \mid z \text{ maximal in } U_b^k\}$ \textbf{if} $b$ completes\\
\hspace*{2.2em}generation $k$ in $\tau$ \textbf{else} $\{U_b^k\}$\\
4: \textbf{for each} $X \in \mathcal{X}$ \textbf{do}\\
5: \hspace*{1em}\textbf{if} $\lambda r_0 - \textsc{MaxClosure}(X, -w) < 1$ \textbf{then return} $\mathsf{false}$\\
6: \textbf{return} $\mathsf{true}$
\end{algbox}

\begin{lemma}\label{lem:cut}
Algorithm~\ref{alg:cut} returns $\mathsf{true}$ if and only if $n_b + \sum_{u \in S} \ell(u) \in V_b$ for every incomplete prefix $S$ of $U_b^k$ under ${\ltExec^\tau}$, using at most $\max(1, |U_b^k|)$ minimum cuts.
\end{lemma}

\begin{proof}
For any subset $S \subseteq U_b^k$, write $(r(S), t(S)) = (r_0, 0) + \sum_{u \in S} (\Delta r(u), \Delta t(u))$. By choice of $\lambda$, every subset satisfies $|t(S)| \le \lambda - 1$. Consequently, if $r(S) \ge 1$ then $\lambda r(S) + t(S) \ge 1$, if $r(S) = 0$ then $\lambda r(S) + t(S) = t(S)$, and if $r(S) \le -1$ then $\lambda r(S) + t(S) \le -1$. Thus $(r(S), t(S)) \in V_b$ holds if and only if $\lambda r(S) + t(S) = \lambda r_0 + \sum_{u \in S} w(u) \ge 1$. When $b$ completes generation $k$, omitting a maximal update preserves downward closure and every proper prefix omits some maximal update. Hence the downward-closed subsets across $X \in \mathcal{X}$ are precisely $\emptyset$, whose value is $\lambda r_0 \ge 1$, together with every incomplete prefix.
\end{proof}

\subsection{Race Freedom and Symbolic Evaluation}\label{app:races}\label{app:symeval}\label{sec:guar-diamond}\label{app:proofs-functional}\label{sec:guarantees}\label{app:proofs-cells}

For a well-synchronized $P$, Proposition~\ref{prop:linear-ext} characterizes race freedom directly.

\restate{racetheorem}{thm:race}

\begin{proof}
If ${\ltExec}$ orders every pair of conflicting events, then Proposition~\ref{prop:linear-ext} ensures that every schedule executes each pair in that same order, so $P$ has no race. Conversely, suppose conflicting events $a, b \in E$ satisfy neither $a \ltExec b$ nor $b \ltExec a$. Let $D$ be the set of all ${\ltExec}$-predecessors of $a$ or $b$. Neither $a$ nor $b$ belongs to $D$ because they are unordered, and $D$ is downward-closed by transitivity. Listing $D$ in ${\ltExec}$-order, then $a, b$, and then the remaining events in ${\ltExec}$-order yields a linear extension of $(E, {\ltExec})$. Swapping the adjacent $a$ and $b$ still respects ${\ltExec}$ and yields a second linear extension. By Proposition~\ref{prop:linear-ext}, both sequences are schedules of $P$ executing $a$ and $b$ in opposite orders, so $P$ has a race.
\end{proof}

Once ${\ltExec}$ orders every conflicting pair, symbolic evaluation extracts the kernel's computation along one simulated schedule. Fix a distinct symbolic variable for each input location in $\Loc_{\mathrm{in}}$, typed expressions for each event's transfer function $f_e$, and a Boolean expression for each guard $g_e$, where expression substitution evaluates compositionally so $p(q)(x) = p(q(x))$. Given schedule $\tau = (e_1, \dots, e_k)$, $\textsc{SymbolicEval}(P, \tau)$ builds symbolic stores $\hat\mu_0, \dots, \hat\mu_k$ starting from the input variables on $\Loc_{\mathrm{in}}$ and $\bot$ elsewhere, setting $\hat\mu_i = \hat\mu_{i-1}[W(e_i) \mapsto f_{e_i}(\hat\mu_{i-1}(R(e_i)))]$ and returning $(\Phi_{\mathrm{low}}^\tau, g_P^\tau)$ with $\Phi_{\mathrm{low}}^\tau = \hat\mu_k(\Loc_{\mathrm{out}})$ and $g_P^\tau = \bigwedge_{i=1}^k g_{e_i}(\hat\mu_{i-1}(R(e_i)))$.

\begin{definition}\label{def:symbolic}
For a well-synchronized, race-free $P$, let $\tau$ be the schedule simulated by Algorithm~\ref{alg:certify}. The \emph{low-level output expression} $\Phi_{\mathrm{low}}$ and \emph{kernel legality guard} $g_P$ are $(\Phi_{\mathrm{low}}, g_P) = \textsc{SymbolicEval}(P, \tau)$.
\end{definition}

\restate{symbolicevaluationtheorem}{thm:det}
\begin{proof}
Let $\tau$ be the simulated schedule and $\tau'$ any schedule of $P$. For any event $e$ and location $\ell \in R(e)$, let $A = \{d \in E \mid \ell \in W(d) \text{ and } d \ltExec e\}$. Every writer $d \neq e$ of $\ell$ outside $A$ conflicts with $e$ and is ordered after $e$ by race freedom. By Proposition~\ref{prop:linear-ext}, the events of $A$ are therefore the exact writers of $\ell$ executing before $e$ in both $\tau$ and $\tau'$. Because the writers in $A$ conflict pairwise, ${\ltExec}$ orders them totally. Thus $e$ reads either the initial value of $\ell$ when $A = \emptyset$, or the value written by the unique last event $d^* \in A$ in both schedules.

By induction along $\tau$, if $e$ reads from $d^*$, then $d^*$ precedes $e$ in $\tau$ and writes identical symbolic expressions in $\tau$ and $\tau'$ by the induction hypothesis. Thus $e$ receives identical operand expressions and produces identical result and guard expressions in both schedules. Applying the same total order to the writers of $\Loc_{\mathrm{out}}$ gives $\Phi_{\mathrm{low}}^{\tau'} = \Phi_{\mathrm{low}}^\tau = \Phi_{\mathrm{low}}$ and the same set of per-event guard conjuncts in $\tau'$ and $\tau$.

Finally, let $\mu_0, \dots, \mu_k$ and $\hat\mu_0, \dots, \hat\mu_k$ be the concrete and symbolic stores along $\tau'$ on input $x$. By induction on step $i$ using compositional substitution, $\hat\mu_i(\ell)(x) = \mu_i(\ell)$ for all $\ell \in \Loc$. The base case $i = 0$ matches on $\Loc_{\mathrm{in}}$ and $\bot$, and step $i$ preserves equality on $W(e_i)$ because $f_{e_i}(\hat\mu_{i-1}(R(e_i))(x)) = f_{e_i}(\mu_{i-1}(R(e_i)))$. At $i = k$, we obtain $\Out(\tau', x) = \mu_k(\Loc_{\mathrm{out}}) = \Phi_{\mathrm{low}}^{\tau'}(x) = \Phi_{\mathrm{low}}(x)$, and $\tau'$ violates no guard on $x$ if and only if every event's guard conjunct holds on $x$, which is equivalent to $g_P(x)$.
\end{proof}

\subsection{Progressive Lifting and Verification Verdict}\label{app:lifting}\label{app:pipeline}\label{sec:guar-policy}\label{sec:solver}

Theorem~\ref{thm:det} yields an exact low-level expression $\Phi_{\mathrm{low}}$, which progressive lifting (\S\ref{sec:planned-expression-lifting}) rewrites into a higher-level expression $\Phi$ while tracking accumulated approximation error $\Delta$ and domain conditions $g_{\mathrm{lift}}$.

\begin{definition}\label{def:lift}\label{def:policy}
Typed expression $p$ \emph{lifts to} $q$ within error $\delta \ge 0$ under condition $g$, written $p \lift{\delta} q$, if for every $o$ satisfying $g(o)$, $p(o)$ and $q(o)$ are finite reals with $\|p(o) - q(o)\|_\infty \le \delta$. A rule set $\mathcal{R}$ of rules $(p \lift{\delta} q, g)$ is \emph{valid} if $p \lift{\delta} q$ holds under $g$ for every rule in $\mathcal{R}$.
\end{definition}

\begin{algbox}{Progressive lifting $\textsc{Lift}(\Phi_{\mathrm{low}}, \mathcal{R})$.}{alg:lift}
\textbf{Inputs:} Low-level expression $\Phi_{\mathrm{low}}$ and rule set $\mathcal{R}$ of rules $(p \lift{\delta} q, g)$.\\[2pt]
1: $\Phi \leftarrow \Phi_{\mathrm{low}}$;\quad $\Delta \leftarrow 0$;\quad $g_{\mathrm{lift}} \leftarrow g_0$\\
2: \textbf{for each} rewrite step replacing $p(y)$ with same-typed $q(y)$ in $\Phi$ via $(p \lift{\delta} q, g) \in \mathcal{R}$\\
\hspace*{1.2em}with certified output bound $\delta_\Phi \ge 0$ under guard $g_\Phi$ \textbf{do}\\
3: \hspace*{1em}$g_{\mathrm{lift}} \leftarrow g_{\mathrm{lift}} \land g_\Phi$;\quad $\Delta \leftarrow \Delta + \delta_\Phi$;\quad $\Phi \leftarrow \Phi[p(y) \mapsto q(y)]$\\
4: \textbf{return} $(\Phi, \Delta, g_{\mathrm{lift}})$
\end{algbox}

Here $g_0(x)$ asserts that $\Phi_{\mathrm{low}}(x)$ is a finite real. A pair $(\delta_\Phi, g_\Phi)$ is certified for step $\Phi_{j-1} \mapsto \Phi_j$ if, whenever $\mathcal{R}$ is valid and $g_\Phi(x)$ holds, $\Phi_{j-1}(x)$ and $\Phi_j(x)$ are finite reals with $\|\Phi_{j-1}(x) - \Phi_j(x)\|_\infty \le \delta_\Phi$. In particular, $g_\Phi(x)$ entails $g(y(x))$ whenever $p(y)$ is evaluated, with $\delta_\Phi = 0$ for exact rules and $\delta_\Phi = L\delta$ in an $L$-Lipschitz context~\cite{lee2016verifying,lee2018math,darulova2017towards}.

\begin{lemma}\label{lem:symbolic}
If $\mathcal{R}$ is valid and $\textsc{Lift}(\Phi_{\mathrm{low}}, \mathcal{R})$ returns $(\Phi, \Delta, g_{\mathrm{lift}})$, then $\Phi_{\mathrm{low}} \lift{\Delta} \Phi$ holds under $g_{\mathrm{lift}}$.
\end{lemma}
\begin{proof}
Let $\Phi_0 = \Phi_{\mathrm{low}}, \Phi_1, \dots, \Phi_m = \Phi$ be the expressions across the $m \ge 0$ applied rewrites with certified bounds $\delta_1, \dots, \delta_m \ge 0$ and guards $g_{\Phi,1}, \dots, g_{\Phi,m}$. When $m = 0$, we have $\Phi = \Phi_{\mathrm{low}}$, $\Delta = 0$, and $g_{\mathrm{lift}} = g_0$, so $\Phi_{\mathrm{low}}(x) = \Phi(x)$ is a finite real with zero difference whenever $g_{\mathrm{lift}}(x)$ holds. For $m \ge 1$, on any input $x$ satisfying $g_{\mathrm{lift}}(x)$, every step guard $g_{\Phi,j}(x)$ holds, so $\Phi_{j-1}(x)$ and $\Phi_j(x)$ are finite reals with $\|\Phi_{j-1}(x) - \Phi_j(x)\|_\infty \le \delta_j$ for each $j$. Summing over $j = 1, \dots, m$ by the triangle inequality gives $\|\Phi_{\mathrm{low}}(x) - \Phi(x)\|_\infty \le \sum_{j=1}^m \delta_j = \Delta$.
\end{proof}

Table~\ref{tab:type-rewrites} lists exact rules ($\delta = 0$) from the type-aware lifting phase (\S\ref{sec:planned-expression-lifting}); each applies only because the operand's type is known.

\begin{table}[t]
  \centering
  \footnotesize
  \setlength{\tabcolsep}{3.5pt}
  \begin{tabular}{@{}lllc@{}}
    \toprule
    Low-level expression & Operand type & Lifted expression & Fig. \\
    \midrule
    $\mathsf{and}(x,\mathtt{0x7fffffff})$
      & $x:\mathsf{fp}_{\mathrm{FP32}}$ & $\mathsf{abs}(x)$ & \\
    $\mathsf{xor}(x,\mathtt{0x80000000})$
      & $x:\mathsf{fp}_{\mathrm{FP32}}$ & $\mathsf{neg}(x)$ & \\
    $\mathsf{and}(p,\mathtt{0x7fff7fff})$
      & $p:\mathsf{vec}_2(\mathsf{fp}_{\mathrm{FP16}})$
      & $\mathsf{merge}(\mathsf{abs}(h_0),\mathsf{abs}(h_1))$
      & \ref{fig:lifting-examples}(c) \\
    $\mathsf{extract}_0(\mathsf{shr}(p,16))$
      & $p:\mathsf{vec}_2(\mathsf{fp}_{\mathrm{FP16}})$ & $h_1$
      & \ref{fig:lifting-examples}(a) \\
    $\mathsf{and}(\mathsf{ashr}(p,s),1)$
      & $p:\mathsf{int}_{32}$ & $\mathsf{extract}_s(p)$
      & \ref{fig:lifting-examples}(b) \\
    \bottomrule
  \end{tabular}
  \caption{Example type-aware rewrites; $p=\mathsf{merge}(h_0,h_1)$ in rows 3-4.}
  \label{tab:type-rewrites}
\end{table}

A verification query $(\Psi, \varepsilon)$ fixes a non-empty set of valid inputs, a real-valued specification $\Psi$, and a tolerance $\varepsilon(x) \ge 0$.

\begin{definition}\label{def:query}
Event graph $P$ \emph{satisfies} $(\Psi, \varepsilon)$ if $P$ passes the graph checks and, on every valid input $x$, every schedule $\tau$ of $P$ violates no guard and satisfies $\|\Out(\tau, x) - \Psi(x)\|_\infty \le \varepsilon(x)$.
\end{definition}

Algorithm~\ref{alg:verify} gives the end-to-end pipeline $\textsc{Verify}(P, \Psi, \varepsilon, \mathcal{R})$ (\S\ref{sec:backends-overview}), where $\textsc{Prove}$ checks the lifted expression $\Phi$ with accumulated error $\Delta$, while $\textsc{Refute}$ checks exact counterexamples on $\Phi_{\mathrm{low}}$ and $g_P$ so unproved lifting conditions return \textsc{unknown} rather than false rejections.

\begin{algbox}{End-to-end verification pipeline $\textsc{Verify}(P, \Psi, \varepsilon, \mathcal{R})$.}{alg:verify}
\textbf{Inputs:} Event graph $P$, query $(\Psi, \varepsilon)$ over valid inputs, rule set $\mathcal{R}$, and sound backends $\textsc{Prove}$ and $\textsc{Refute}$.\\[2pt]
1: \textbf{if not} $P$ passes the graph checks (with simulated schedule $\tau$) \textbf{then return} \textsc{reject}\\
2: $(\Phi_{\mathrm{low}}, g_P) \leftarrow \textsc{SymbolicEval}(P, \tau)$\\
3: \textbf{if} a constant guard in $g_P$ is false \textbf{then return} \textsc{reject}\\
4: $(\Phi, \Delta, g_{\mathrm{lift}}) \leftarrow \textsc{Lift}(\Phi_{\mathrm{low}}, \mathcal{R})$\\
5: \textbf{if} $\textsc{Prove}(\forall\text{ valid }x, g_P(x) \land g_{\mathrm{lift}}(x) \land \|\Phi(x) - \Psi(x)\|_\infty + \Delta \le \varepsilon(x))$\\
\hspace*{1.2em}\textbf{then return} \textsc{accept}\\
6: \textbf{if} $\textsc{Refute}(\exists\text{ valid }x, \neg g_P(x) \lor \|\Phi_{\mathrm{low}}(x) - \Psi(x)\|_\infty > \varepsilon(x))$\\
\hspace*{1.2em}\textbf{then return} \textsc{reject}\\
7: \textbf{return} \textsc{unknown}
\end{algbox}

\begin{theorem}[Verification]\label{lem:policy}
Let $(\Psi, \varepsilon)$ be a query, $\mathcal{R}$ a valid rule set, and $\textsc{Prove}$ and $\textsc{Refute}$ sound. If $\textsc{Verify}(P, \Psi, \varepsilon, \mathcal{R})$ returns \textsc{accept}, then $P$ satisfies $(\Psi, \varepsilon)$. Conversely, when $P$ passes the graph checks, returning \textsc{reject} implies that $P$ does not satisfy $(\Psi, \varepsilon)$.
\end{theorem}
\begin{proof}
Suppose $\textsc{Verify}$ returns \textsc{accept}. Then $P$ passes the graph checks, and soundness of $\textsc{Prove}$ gives $g_P(x)$, $g_{\mathrm{lift}}(x)$, and $\|\Phi(x) - \Psi(x)\|_\infty + \Delta \le \varepsilon(x)$ for every valid $x$. For any schedule $\tau$ of $P$, Theorem~\ref{thm:det} ensures $\tau$ violates no guard and has $\Out(\tau, x) = \Phi_{\mathrm{low}}(x)$, while Lemma~\ref{lem:symbolic} gives $\|\Phi_{\mathrm{low}}(x) - \Phi(x)\|_\infty \le \Delta$; by the triangle inequality, $\|\Out(\tau, x) - \Psi(x)\|_\infty \le \Delta + (\varepsilon(x) - \Delta) = \varepsilon(x)$.

Conversely, suppose $P$ passes the graph checks and $\textsc{Verify}$ returns \textsc{reject}. Either a false constant guard in $g_P$ or soundness of $\textsc{Refute}$ yields a valid input $x$ with $\neg g_P(x)$ or $\|\Phi_{\mathrm{low}}(x) - \Psi(x)\|_\infty > \varepsilon(x)$. By Theorem~\ref{thm:det}, on input $x$ the simulated schedule $\tau$ either violates a guard or has $\|\Out(\tau, x) - \Psi(x)\|_\infty > \varepsilon(x)$, so $P$ does not satisfy $(\Psi, \varepsilon)$.
\end{proof}

%% file: sections/appendix-ptx.tex
\section{PTX Modeling and Lowering}
\label{app:ptx}\label{app:ptx-assumptions}

\begin{table*}[t]
  \centering
  \footnotesize
  \setlength{\tabcolsep}{4pt}
  \renewcommand{\arraystretch}{1.05}
  \begin{tabular*}{\textwidth}{@{\extracolsep{\fill}}llll@{}}
    \toprule
    In $P$ & PTX instructions & Representation & Key lowering rule \\
    \midrule
    \textbf{$(E, {\dep})$} & \texttt{ld}, \texttt{st} & single access & Global and shared accesses use the generic proxy \\
     & \texttt{cp.async}, \texttt{cp.async.bulk}, TMA, CLC & $\mathit{issue} \dep \mathit{effect} \dep \mathit{complete}$ & Issuing thread continues from $\mathit{issue}$ without waiting \\
     & \texttt{tcgen05.\{ld,st\}} & $\mathit{issue} \dep \mathit{effect} \dep \mathit{complete}$ & Same-warp \texttt{ld}/\texttt{st} pairs pipeline in issue order \\
     & \texttt{mbarrier.\{test,try\}\_wait.parity} & $\mathit{wait} \dep \mathit{wait\text{-}return}$ & Waits until the barrier parity bit flips \\
    \addlinespace[2pt]
    \textbf{$B$} & \texttt{bar.\{sync,arrive\}}, \texttt{bar.warp.sync}, \texttt{wgmma} & release barrier & Orders memory accesses across participating threads \\
     & \texttt{mbarrier.arrive} & two-counter barrier & Release arrival decrements the arrival count $r$ \\
     & \texttt{cp.async.mbarrier.arrive}, \texttt{tcgen05.commit} & async-tracked & Releases only tracked operations of the issuer \\
     & \texttt{cp.async.\{,bulk.\}wait\_group\{.read\}} & wait group & With \texttt{.read}, waits only on TMA store reads \\
     & \texttt{mbarrier.\{expect\_tx,complete\_tx\}} & relaxed update & Updates byte count $t$ without releasing prior accesses \\
     & \texttt{barrier.cluster.arrive.relaxed} & relaxed update & Prior thread fence releases earlier memory accesses \\
     & \texttt{shfl.sync}, \texttt{elect.sync}, \texttt{ldmatrix} & execution-only & Synchronizes lane execution without ordering memory \\
    \addlinespace[2pt]
    \textbf{$\mathcal{C}$} & generic/async write $\to$ read & \textsc{Through} & Requires \texttt{fence.proxy.async} unless completion implies it \\
     & generic write $\to$ tensor-map read & \textsc{Through} & Requires \texttt{tensormap::generic.release} then \texttt{.acquire} \\
     & \texttt{tcgen05.\{alloc,dealloc\}}, permit release & \textsc{Between}, \textsc{Ordered}, \textsc{Before} & Accesses stay in live extent and CTA allocs stay ordered \\
     & \texttt{mbarrier.\{init,inval\}} & \textsc{Between} & Uses fall between \texttt{init} and \texttt{inval} without double init/inval \\
    \bottomrule
  \end{tabular*}
  \caption{Instantiation of the shared event graph $P = (E, {\dep}, B, \mathcal{C})$ for NVIDIA PTX. Arrows in $(E, {\dep})$ denote causal edges. Bulk, TMA load, and CLC completions already imply a proxy fence and need no extra \texttt{fence.proxy.async}.}
  \label{tab:ptx-lowering}
\end{table*}

This appendix instantiates the shared event graph $P = (E, {\dep}, B, \mathcal{C})$ of Appendix~\ref{app:shared} for NVIDIA PTX, including Blackwell SM100. The frontend emulates PTX ISA version~9.4. To transfer Appendix~\ref{app:shared}'s guarantees to PTX hardware, we state the weak-memory premise that links PTX causality to $P$, explain the lowering summarized in Table~\ref{tab:ptx-lowering}, and record our remaining modeling boundaries.

\para{DRF weak-memory premise.}
Unlike strong-memory verifiers that omit fences and proxy visibility~\cite{wu2026sentryward}, \sys follows the DRF approach~\cite{adve1990weak,lustig2019ptx} rather than modeling racy PTX executions, encoding PTX fences and proxy visibility in ${\ltExec}$ and $\mathcal{C}$ so accepted kernels reduce to schedules of $P$. Specifically, the frontend tracks the \texttt{generic}, \texttt{async}, and \texttt{tensormap} memory proxies alongside release, async-tracked, relaxed, and execution-only synchronization~\cite{nvidiaPtxIsa}. Within a CTA or single-CTA cluster, we assume that PTX strong synchronization and proxy-fenced causal paths compose transitively into PTX causality order~\cite{nvidiaPtxIsa,lustig2019ptx}. Under this assumption, passing well-synchronization, conflict ordering on ${\ltExec}$, and the PTX rules in $\mathcal{C}$ ensures that every modeled PTX execution follows a schedule of $P$.

\para{Instantiating $(E, {\dep}, B, \mathcal{C})$.}
Table~\ref{tab:ptx-lowering} maps each PTX instruction family onto the components of $P$ using three design principles.
\begin{itemize}[nosep,leftmargin=*]
  \item \emph{Events and causal order $(E, {\dep})$.} Register computations build typed expressions without emitting events, and local, parameter, and constant memory remain thread-private. Synchronous global and shared accesses emit single events along each thread's program order. In contrast, asynchronous operations split into $\mathit{issue} \dep \mathit{effect} \dep \mathit{complete}$. Because the issuing thread continues directly from $\mathit{issue}$, the engine's memory effect stays unordered with later thread instructions until explicit synchronization orders it. Similarly, a barrier polling loop collapses failed probes into one $\mathit{wait} \dep \mathit{wait\text{-}return}$ pair, separating wait entry from barrier release.
  \item \emph{Counting barriers $B$.} PTX synchronization primitives lower to counting barriers in $B$, but they differ in which prior operations they release~\cite{nvidiaPtxIsa}. Release arrivals order all prior accesses of the arriving thread before the matching wait-return. Async-tracked arrivals order only the asynchronous operations they explicitly track, leaving unrelated earlier thread accesses unordered. Relaxed updates advance barrier counters without releasing prior memory accesses, so \texttt{barrier.cluster.arrive.relaxed} relies on a prior thread fence to release earlier writes. Execution-only warp primitives likewise synchronize lane execution without establishing memory order.
  \item \emph{Custom checks $\mathcal{C}$.} PTX obligations beyond execution order ${\ltExec}$ instantiate the \textsc{Through}, \textsc{Ordered}, \textsc{Before}, and \textsc{Between} check objects of Section~\ref{sec:planned-custom-checks}, extending Table~\ref{tab:ptx-custom-checks}. \textsc{Through} checks require an intervening fence along ${\ltExec}$ between ordered accesses. This mechanism enforces write-to-read proxy visibility between generic and async accesses in both directions as well as two-step tensor-map release--acquire fences. \textsc{Between}, \textsc{Ordered}, and \textsc{Before} checks bound resource lifetimes and allocation protocols. They keep every \texttt{mbarrier} and tensor-memory use inside its live allocation window, order overlapping reallocations, totally order CTA allocations, and keep allocations ahead of permit release. For tensor memory, implicit \texttt{tcgen05.ld} and \texttt{tcgen05.st} pipelining orders accesses within a warp, but it does not prove completion before deallocation. The \textsc{Between} lifetime check therefore still requires explicit completion before freeing tensor memory.
\end{itemize}

\para{Modeling boundary and assumptions.}
Static unfolding fixes the event graph under a fixed launch configuration, and atomics and nondeterministic instructions remain out of scope, as discussed in Section~\ref{sec:limits}. Transferring verification results to hardware further assumes faithful PTX-to-native compilation and idealized real arithmetic. Our proxy-fence rules check write-to-read visibility across proxies on a single CTA, leaving cross-proxy write-after-read and write-after-write fences and finer fence scopes outside the checked fragment; those checks are therefore best-effort beyond write-to-read visibility. Tensor-core operation ordering for \texttt{tcgen05.mma}, \texttt{tcgen05.cp}, and \texttt{tcgen05} fences is also out of scope. The frontend skips their memory accesses, so full graph verification returns \textsc{unknown} at best. That said, \sys still checks every other graph rule and functional equivalence on those kernels; Table~\ref{tab:library-evaluation} rejects any kernel that fails a checked rule and only counts it as accepted when all checked rules and functional equivalence pass. Two additional PTX ISA preconditions govern register reconfiguration and storage validity~\cite{nvidiaPtxIsa}. Successive \texttt{setmaxnreg} instructions require explicit warpgroup synchronization, and barrier or descriptor storage must remain valid through all outstanding asynchronous uses. Finally, our Cluster Launch Control model assumes that cancellation requests do not steal work. Under that assumption, executing \texttt{clusterlaunchcontrol.\allowbreak query\_cancel.\allowbreak get\_first\_ctaid} violates its success precondition~\cite{nvidiaPtxIsa}. This check catches kernels that decode cancellation responses unconditionally, while leaving successful work-stealing schedules outside our verification claim.

%% file: sections/appendix-amd.tex
\section{AMD Modeling Instructions}
\label{app:amd-modeling}

\para{Model scope.}
The AMD frontend interprets the supported assembly for the selected
target. Our evaluation uses CDNA4 \texttt{gfx950}. Workgroup dimensions
and the event structure are fixed by static unfolding
(\S\ref{sec:model-targets}). The model retains physical register
assignments, so compiler-generated register reuse remains visible to
verification.

\para{Instruction effects and active lanes.}
Each supported instruction supplies register and memory reads, writes,
and legality conditions. Scalar state is shared within a wavefront;
vector state is lane-specific. Vector accesses follow the instruction's
\texttt{EXEC}-mask semantics, while scalar operations retain their
scalar behavior~\cite{amdCdna4Isa}. Lane activity affecting memory or
synchronization must satisfy the same input-independent graph
requirement. Operand widths, bitcasts, and buffer-descriptor bounds
remain part of the instruction semantics.

\para{Completion and barriers.}
\sys models global memory loads and stores as asynchronous primitives:
the instruction only issues the access, the wavefront continues while
it is in flight, and its completion is a separate event. The relevant
\texttt{vmcnt}/\texttt{lgkmcnt} counters determine what
\texttt{s\_waitcnt} guarantees; different instruction classes may
complete out of order. A wait establishes completion for its wavefront,
whereas \texttt{s\_barrier} coordinates participating wavefronts in a
workgroup. LDS writes that other wavefronts read must complete before
the barrier; \texttt{lgkmcnt(0)} provides this completion
condition~\cite{amdCdna4Isa}. \sys does not handle \texttt{lgkmcnt}
thresholds larger than~0 for this case, and we have not encountered
one in any kernel we tested.

\para{Register hazards and guarantees.}
Instruction-specific hazards require the documented delays, supplied
by independent instructions or \texttt{s\_nop}~\cite{amdCdna4Isa}.
These requirements are distinct from the functional effects of register
overwrites. Unsupported instructions
leave verification unresolved. Floating-point rounding and exceptional
values remain subject to \S\ref{sec:limits}; the model is not a
cycle-accurate performance simulation.

%% file: sections/appendix-trainium.tex
\section{Trainium Modeling Assumptions}
\label{app:trainium-assumptions}

\para{Model scope.}
\sys models NKI.ISA from Neuron SDK~2.33, the lowest-level documented
interface, rather than the native instruction stream. A Trainium finding is therefore a counterexample in the model, and we
report it separately from defects reproduced on hardware. NKI Python
source code does not contain explicit synchronization. Instead, the
Neuron compiler inserts it as semaphore
waits~\cite{sung2027barrierfree}, based on data dependencies that
neither that work nor the documentation defines in all cases. \sys
therefore makes assumptions about what the compiler orders.

\para{Ordering assumptions.}
\sys assumes that the Neuron compiler orders reads after the writes
they depend on, and orders writes after earlier reads of memory
(RAW and WAR hazards). \sys assumes no such ordering across
iterations of \texttt{affine\_range}, which the documentation declares
independent. Accumulations by \texttt{nc\_matmul} and additions by
\texttt{tensor\_tensor} commute across iterations, each applied atomically in
some order. For tiles that a kernel places itself, which may overlap,
\sys assumes that hazards are tracked through the bytes the tiles
share rather than per tile. Finally, \sys assumes that there is no
ordering between two writes with no read between them, or between
DMAs whose descriptors are generated out of band. These assumptions add order,
so a compiler that enforced less could exhibit races that \sys misses. Conversely,
\sys does not assume that two writes with no read between them are ordered
(WAW). This choice can only add reported races. Finally,
\sys checks one core running one kernel instance, assumes that kernel
arguments are distinct HBM tensors, that each instruction reads all
of its operands before writing any, and that the compiler's own
allocation of unplaced tiles is correct.